\PassOptionsToPackage{numbers,sort&compress}{natbib}
\documentclass[aps,pra,a4paper,onecolumn,notitlepage,nofootinbib,superscriptaddress,floatfix,10pt]{revtex4-2}

\usepackage[utf8]{inputenc}
\usepackage[english]{babel}
\usepackage{amsmath,amssymb,amsthm,mathtools}

\usepackage{aliascnt,booktabs,array}
\usepackage[shortlabels]{enumitem}
\usepackage{graphicx}
\usepackage{xcolor}
\usepackage{tikz}
\usetikzlibrary{arrows.meta,calc,positioning,decorations.pathreplacing}
\usepackage{needspace}

\usepackage[pdfpagelabels,setpagesize]{hyperref}
\hypersetup{
 colorlinks=true,  
 linkcolor=red,
 citecolor=orange,
 urlcolor=red,
 pdftitle={Approximate quantum Fourier transform with linear gate complexity},
 pdfauthor={Antonio A. Mele, Jens Eisert, and Lennart Bittel},
 pdfsubject={Adaptive circuits for the quantum Fourier transform with inverse-polynomial error in diamond norm}
}
\usepackage{bookmark}
\usepackage[nameinlink,noabbrev]{cleveref}
\crefname{theorem}{Theorem}{Theorems}
\Crefname{theorem}{Theorem}{Theorems}
\crefname{section}{Section}{Sections}
\crefname{subsection}{Section}{Sections}
\crefname{paragraph}{Section}{Sections}
\Crefname{paragraph}{Section}{Sections}
\makeatletter
\renewcommand{\p@paragraph}{\thesection\ifnum\value{subsection}>0\,\Alph{subsection}\fi\ifnum\value{subsubsection}>0\,\arabic{subsubsection}\fi\,}
\makeatother
\crefname{appendix}{Appendix}{Appendices}
\Crefname{appendix}{Appendix}{Appendices}

\newsavebox{\qftImplementationFigure}
\newcommand{\qftmeter}[1]{%
 \tikz[baseline=-0.5ex,x=1cm,y=1cm]{%
  \path[use as bounding box] (-0.25,-0.15) rectangle (0.48,0.29);
  \draw[line width=0.5pt] (-0.22,-0.06) arc[start angle=180,end angle=0,radius=0.19];
  \draw[-{Latex[length=1.2mm,width=0.8mm]},line width=0.55pt] (-0.07,-0.11)--(0.15,0.25);
  \node[anchor=west,inner sep=0pt,minimum width=0pt,minimum height=0pt,
        font=\scriptsize] at (0.25,0.035) {$#1$};
 }}

\definecolor{qftPhase}{HTML}{983543}
\definecolor{qftReadout}{HTML}{A14E0D}
\definecolor{qftCorrect}{HTML}{12665E}
\definecolor{qftInk}{HTML}{28343E}
\definecolor{qftFrame}{HTML}{928986}
\tikzset{
 qft wire/.style={draw=qftInk,line width=0.55pt},
 qft classical/.style={draw=qftReadout,densely dashed,-{Latex[length=1.4mm]},line width=0.55pt},
 qft gate/.style={draw=qftInk,fill=white,minimum height=0.48cm,inner sep=2.5pt},
 qft stage/.style={font=\small\bfseries,align=center},
 qft frame/.style={draw=qftFrame,fill=white,line width=0.55pt,rounded corners=2pt},
 qft title/.style={qft stage,fill=white,inner xsep=6pt,inner ysep=2pt},
 qft interaction/.style={draw=qftPhase,fill=qftPhase!6,rounded corners=2pt},
 qft readout/.style={draw=qftReadout,fill=qftReadout!8,rounded corners=2pt},
 qft correction/.style={draw=qftCorrect,fill=qftCorrect!8,rounded corners=2pt},
 qft meter/.style={draw=qftReadout,fill=qftReadout!15},
 qft correction gate/.style={draw=qftCorrect,fill=qftCorrect!10}
}
\newtheorem{theorem}{Theorem}[section]
\newaliascnt{lemma}{theorem}\newtheorem{lemma}[lemma]{Lemma}\aliascntresetthe{lemma}
\crefname{lemma}{Lemma}{Lemmas}\Crefname{lemma}{Lemma}{Lemmas}
\newaliascnt{corollary}{theorem}

\aliascntresetthe{corollary}
\crefname{corollary}{Corollary}{Corollaries}
\Crefname{corollary}{Corollary}{Corollaries}

\DeclareMathOperator{\Tr}{Tr}\DeclareMathOperator{\diag}{diag}

\DeclareMathOperator{\poly}{poly}\DeclareMathOperator{\Dec}{Dec}
\newcommand{\Z}{\mathbb Z}
\newcommand{\ket}[1]{\lvert #1\rangle}\newcommand{\bra}[1]{\langle #1\rvert}

\newcommand{\tnorm}[1]{\left\lVert #1\right\rVert_1}
\newcommand{\dnorm}[1]{\left\lVert #1\right\rVert_\diamond}

\newcommand{\Fcal}{\mathcal F}\newcommand{\Ucal}{\mathcal U}

\newcommand{\CNOT}{\mathrm{CNOT}}
\newcommand{\Swap}{\mathrm{SWAP}}

\newcommand{\rhok}[1]{\ket{F_{#1}}\!\bra{F_{#1}}}
\newcommand{\eps}{\varepsilon}
\newcommand{\je}[1]{#1}

\begin{document}
\pagestyle{plain}
\raggedbottom

\title{Approximate quantum Fourier transform with linear gate complexity}

\author{Antonio A. Mele}
\affiliation{\mbox{Dahlem Center for Complex Quantum Systems, Freie Universit\"at Berlin, 14195 Berlin, Germany}}
\author{Jens Eisert}
\affiliation{\mbox{Dahlem Center for Complex Quantum Systems, Freie Universit\"at Berlin, 14195 Berlin, Germany}}
\affiliation{Helmholtz-Zentrum Berlin f\"ur Materialien und Energie, 14109 Berlin, Germany}
\author{Lennart Bittel}
\affiliation{\mbox{Dahlem Center for Complex Quantum Systems, Freie Universit\"at Berlin, 14195 Berlin, Germany}}
\date{\today}

\begin{abstract}
The quantum Fourier transform is a ubiquitous subroutine in quantum algorithms, yet the optimal gate complexity of approximating it has remained unknown. Here we give an adaptive circuit that approximates the $n$-qubit quantum Fourier transform to any fixed inverse-polynomial accuracy in diamond norm using $\Theta(n)$ elementary quantum operations, which is asymptotically optimal. The algorithm has near-linear classical runtime and can be compiled into an adaptive Clifford+$T$ circuit with a linear total gate count. Our construction teleports the transform by injecting smaller QFT Choi states on $O(\log n)$ qubits each, which we prepare at linear quantum cost by combining the cheaper preparation of imperfect copies with error correction, classical decoding, and recycling.
\end{abstract}
\maketitle

\vspace*{-12pt}
\section{Introduction}\label{sec:intro}

The \emph{quantum Fourier transform} (QFT) is a fundamental
subroutine in quantum algorithms, most notably in period
finding~\cite{Shor97} and phase estimation~\cite{Kit95,CEMM98}.
The well-known textbook circuit for the $n$-qubit QFT uses $O(n^2)$ gates,
with one Hadamard gate per qubit, one controlled phase rotation
per pair of qubits and a final reversal of the qubit order~\cite{NC10}.
A recent result~\cite{DF26} shows (under the so-called variable-count
version of the weak counting exponential time hypothesis~\cite{MIT26SH})
that even adaptive circuits require $\Omega(n\sqrt{\log n})$
gates to implement the QFT \emph{exactly}.

However, an approximation with inverse-polynomial error is often
all one needs in applications, and we can achieve this accuracy
with $O(n\log n)$ gates by just keeping the largest controlled
phase rotations in the textbook circuit~\cite{Cop94,CW00}.
Furthermore, building on the connection between the QFT and integer
multiplication~\cite{CW00,ACH03}, Ref.~\cite{KMPS26}
reduced the gate count to $O(n\log\log n)$, and Ref.~\cite{Zhou26}
subsequently obtained an even smaller, though still superlinear,
bound using faster multiplication algorithms~\cite{OAI26Mult,MultCommunity26,OAI26Tapes}.
Since a simple argument gives a lower bound of $\Omega(n)$
elementary quantum operations even at this accuracy
(Appendix~\ref{app:lower-bound}), we ask
\par\medskip
{\centering
\emph{Can we effectively approximate the $n$-qubit QFT with only $O(n)$
elementary quantum operations?}\par}
\medskip

In this work, we answer this question by showing that, with
measurements and classical feedforward, the gate complexity of
approximating the $n$-qubit QFT to any fixed inverse-polynomial
accuracy in diamond norm is $\Theta(n)$.
We use the diamond norm because it ensures that the error bound
holds even when the input is entangled with other registers.
In particular, replacing $r$ calls to the QFT by approximations
with error at most $\eps$ each changes the final state by at most
$r\eps$ in trace norm and hence the outcome distribution of any
subsequent measurement by at most $r\eps/2$ in total variation distance.

We denote the $n$-qubit QFT and the corresponding quantum channel by
\[
 F_{2^n}\ket{x}\coloneqq
 2^{-n/2}\sum_{y=0}^{2^n-1}e^{2\pi ixy/2^n}\ket{y},
 \qquad
 \Fcal_n(\rho)\coloneqq F_{2^n}\rho F_{2^n}^\dagger.
\]

In our adaptive circuit model, each operation may depend on previous
measurement outcomes, and each single-qubit gate, single-qubit
measurement, reset, or CNOT between any two qubits counts as one
elementary quantum operation (Section~\ref{sec:prelim}).
Our main result can be expressed as follows.

\begin{theorem}[Optimal approximate QFT]\label{thm:main}
Let $\eps=1/\poly(n)$ be any fixed inverse-polynomial target error.
For all sufficiently large $n$, we can adaptively implement a channel
$\widetilde{\Fcal}_n$ satisfying
\begin{equation}\label{eq:optimal-qft}
 \dnorm{\widetilde{\Fcal}_n-\Fcal_n}\le\eps
 \qquad\text{using}\qquad
 \Theta(n)\ \text{elementary quantum operations}.
\end{equation}
The implementation uses $O(n\log n)$ classical bit operations and
$O(\log^2 n)$ auxiliary qubits.
Conversely, any such approximation requires $\Omega(n)$ elementary
quantum operations.
\end{theorem}

Moreover, by the constant-overhead compilation theorem of
Zhang et al.~\cite{ZTKGG26}, we obtain an adaptive Clifford+$T$
circuit with the same accuracy and a total of $O(n)$ gates
from $\{H,T,\CNOT\}$.

Roughly, our algorithm works by dividing the input into blocks of
$b=\Theta(\log n)$ qubits, applying the QFT to each block in turn
and coupling it to the next (see Fig.~\ref{fig:implementation}(b)).
Our first key observation is that
we can implement each transform and each coupling with one copy of the
\emph{Choi state of the $2b$-qubit QFT} and $O(b)$ operations
(see Fig.~\ref{fig:coupling}),
so we can process all $O(n/b)$ blocks in linear depth using $O(n)$
quantum operations. Our second key observation is that we can prepare all
these copies to the desired accuracy at linear quantum cost by retaining only a constant
number of controlled phase rotations per qubit and correcting
the resulting errors jointly, one batch at a time
(see Figs.~\ref{fig:raw-preparation} and~\ref{fig:factory}).

\subsection{Proof overview}\label{sec:proof-overview}

In the proof, we first assume that we have ideal Fourier Choi
states and then show how to prepare them to the required accuracy.

\begin{enumerate}[label=(\arabic*),leftmargin=2em,itemsep=8pt,topsep=8pt,parsep=3pt]
\item \textbf{Implementing the QFT with ideal resource states
(Section~\ref{sec:implementation}).}
We first show that the exact QFT admits a decomposition in which
we Fourier transform each block in turn and couple it to all
subsequent blocks (Figure~\ref{fig:implementation}(a)).
Keeping only the couplings between neighboring blocks introduces
an error that decreases exponentially with the block size $b$, so
$b=\Theta(\log n)$ suffices for inverse-polynomial accuracy
(Figure~\ref{fig:implementation}(b)).

Up to a final block reversal, the approximate circuit thus alternates
between a QFT on a single block and a phase coupling between
neighboring blocks. We implement either operation by injecting
one copy of the same resource state, the \emph{Choi state}
$\ket{F_p}$ of the $p$-qubit QFT with $p=2b$
(Figure~\ref{fig:coupling}).

Given ideal copies of this state, the $Q=\Theta(n/\log n)$ transforms and
couplings take $O(p)$ quantum operations each, hence $O(Qp)=O(n)$
in total (Lemma~\ref{lem:implementation}). Preparing each copy
with the standard QFT circuit would cost $\Theta(p^2)$ gates,
so it remains to reduce the average cost per copy to $O(p)$.

\item \textbf{Preparing the resource states
(Section~\ref{sec:preparation}).}
Here, we first show how to prepare an imperfect copy of $\ket{F_p}$
with $O(p)$ gates by keeping only a constant number of the largest
controlled phase rotations per qubit (Figure~\ref{fig:raw-preparation}).
We then make the key observation that we can correct a batch of
$m$ imperfect copies with high probability using just $m/2$ ideal
copies of $\ket{F_p}$ as \emph{checks}. We prepare only the first
$m/2$ checks exactly. We use half of each corrected batch for the
QFT and recycle the other half as checks for the next batch
(Figure~\ref{fig:factory}).

Independent random shifts and matching phase rotations let us describe
each copy's error by two $p$-bit integers, the \emph{phase label} $u$
and the \emph{shift label} $v$.
We divide the checks into $m/4$ pairs and let each pair interact
with a group of copies (Figure~\ref{fig:check-arithmetic}).
If both checks are ideal, measuring them gives us the sums of the
phase and shift labels in that group, both modulo $2^p$. We recover
the individual labels from these sums by classical decoding~\cite{SS96}.
(The decoder exploits the fact that, at any given bit position of $u$ or $v$,
we typically see a change from $0$ to $1$ or vice versa in only a
small fraction of the copies [Lemma~\ref{lem:raw}].)
Whenever we recover both labels of a copy correctly, we restore
$\ket{F_p}$ with $O(p)$ gates by applying a phase correction
followed by a shift to its second register.

Reusing half of the corrected copies as checks can propagate a
decoding error from one batch to the next, but we show that a
batch size $m=\Theta(\log n)$
suffices to keep the joint error of all $Q$ copies inverse-polynomial
(Lemma~\ref{lem:preparation}).

Concerning the total gate complexity, we use $O(mp^2)$ gates to
prepare the initial checks and $O(mp)$ operations to prepare and
correct each batch (since each copy interacts with only a constant
number of checks), for a total of $O(Qp+mp^2)=O(n)$ quantum operations.
Concerning the number of auxiliary qubits, $O(mp)=O(\log^2 n)$
suffice since we store only one batch and its checks at a time.
Concerning the classical runtime, decoding all batches takes
$O(n\log\log n)$ bit operations, while specifying the qubit addresses
and rotation angles for the $O(n)$ circuit instructions, including
the corrections we apply after decoding, takes $O(n\log n)$ bit operations.
\end{enumerate}

In the circuit, we interleave the two steps, preparing the Fourier
Choi states in batches and consuming them as needed for the
successive block QFTs and phase couplings.
In Section~\ref{sec:mainproofs}, we combine
Lemmas~\ref{lem:implementation} and~\ref{lem:preparation} to prove
the upper bounds in Theorem~\ref{thm:main}. We prove the matching
lower bound on the number of quantum operations in Appendix~\ref{app:lower-bound}.

\Needspace{7\baselineskip}
\subsection{Related work}

\noindent\textbf{Exact QFT.}
In 1994, Shor~\cite{Shor94} used the QFT in his algorithms for
factoring and computing discrete logarithms. The standard circuit,
obtained independently by Coppersmith and Deutsch~\cite{Cop94,EJ96,Shor97},
uses $O(n^2)$ gates and has linear depth~\cite{MN98b}.
In 1995, Griffiths and Niu~\cite{GN96} showed that $O(n)$ adaptive
single-qubit operations suffice if we only wish to measure in the
Fourier basis, whereas here we need the transformed state itself.

Building on Ref.~\cite{Cleve94}, Cleve and Watrous~\cite{CW00}
reduced the exact QFT to integer multiplication in 2000, obtaining
$O(n\log^2 n\log\log n)$ gates at linear depth. With the faster
multiplication algorithm of Ref.~\cite{HvdH21}, the same construction
uses $O(n\log^2 n)$ gates.
Even without auxiliary qubits, $O(n^{1+\delta})$ gates
suffice for any fixed $\delta>0$~\cite{KMY24}.
In 2026, Kayal~et~al.~\cite{KMPS26} further improved the reduction,
bringing the gate count down to $O(n\log n)$, and Zhou~\cite{Zhou26}
used faster multiplication~\cite{OAI26Tapes} to reach
$O(n(\log n)^{1/2+\delta})$ for both unitary and adaptive
circuits. Here we count each exact single-qubit rotation as one gate.
Under the variable-count version of the weak counting exponential
time hypothesis~\cite[Sec.~2]{MIT26SH}, Dong and Fan~\cite{DF26}
proved a nearly matching lower bound of $\Omega(n\sqrt{\log n})$
two-qubit gates even for adaptive circuits.

\Needspace{4\baselineskip}
\par\medskip\noindent\textbf{Approximate QFT.}
In 1994, Coppersmith~\cite{Cop94} observed that by omitting the
smallest controlled phase rotations we can approximate the QFT to
within $\eps$ in operator norm using $O(n\log(n/\eps))$ gates
and linear depth~\cite{CW00}.
In 2000, Cleve and Watrous~\cite{CW00} reduced the depth to $O(\log n)$
for inverse-polynomial $\eps$ without increasing the asymptotic gate
count and proved that this depth is optimal for unitary circuits of
one- and two-qubit gates. Hales~\cite{Hales02} then reduced the number
of auxiliary qubits from $O(n\log n)$ to $O(n)$ at the same depth.
With measurements and classical feedforward, we can achieve constant
quantum depth~\cite{BFLN24} (see also Ref.~\cite{HS05}) and logarithmic
depth on a line of $4n$ qubits, up to a reversal of the output
order~\cite[Theorem~1.2]{BSW25}.
In 2025, Kahanamoku-Meyer~et~al.~\cite{KBBGC25} gave two approximate
QFT circuits with $O(n\log n)$ gates, logarithmic depth and no
intermediate measurements, one that uses no auxiliary qubits and
achieves inverse-polynomial error in squared Euclidean distance
averaged over inputs drawn uniformly from any orthonormal basis~\cite[Def.~1]{KBBGC25},
and another that uses randomization and $O(n/\log n)$ auxiliary
qubits to achieve inverse-polynomial worst-case error in diamond
norm~\cite[Sec.~2.1]{KBBGC25}.
They also analyzed the block decomposition we use in
Figure~\ref{fig:implementation}(b)~\cite[Appendix~B]{KBBGC25}.
For Clifford+$T$ circuits, $O(n\log n)$ $T$ gates suffice to
approximate a measurement in the Fourier basis~\cite{Goto14}. Building on work by
Gidney~\cite{Gid16,Gid18}, Refs.~\cite{NSM20,PA25} achieved the same
scaling while retaining the quantum output.
For inverse-polynomial accuracy, we can again reduce the QFT to
integer multiplication, now on $O(\log n)$-bit integers~\cite{ACH03,Aho04},
giving a total of $O(n(\log\log n)^2)$ gates with the algorithm
of Ref.~\cite{HvdH21}.
In 2026, Kayal~et~al.~\cite{KMPS26} reduced the gate count to
$O(n\log\log n)$, and Zhou~\cite{Zhou26} further reduced it to
$O(n(\log\log n)^{1/2+\delta})$ for a unitary Clifford+$T$
circuit.

\section{Circuit model and basic operations}\label{sec:prelim}

We count each exact single-qubit gate, single-qubit measurement,
reset or CNOT between any two qubits as one elementary quantum
operation. We initialize auxiliary qubits in product stabilizer
states and return the output to the input wires.
We bound all costs in the worst case over measurement outcomes
and classical random choices.
We count classical bit operations in a random-access model,
including preprocessing, decoding and circuit generation.
For example, adding or shifting $k$-bit integers takes $O(k)$
bit operations, as does reading or writing a $k$-bit integer
at a $k$-bit address.
We measure state errors in trace norm $\|\cdot\|_1$ and channel
errors in diamond norm $\|\cdot\|_\diamond$, and write
$\|\cdot\|_{\rm op}$ for the operator norm~\cite{Wat18}.

Both the implementation of the QFT and the preparation of the
Fourier Choi states require modular additions, phase corrections,
and measurements in the Fourier basis. We recall how to perform
each of these operations on $q$-qubit registers using $O(q)$
elementary quantum operations. We write
$x=\sum_{j=0}^{q-1}2^jx_j$ for the integer encoded by $\ket x$,
with $x_j\in\{0,1\}$ and $x_0$ the least significant bit.

\Needspace{7\baselineskip}
\paragraph{Modular addition and phase corrections.}
Using the adder of Ref.~\cite[Sec.~4.1 and Table~1]{CDKM04},
we can implement
\[
 \ket x\ket y\ket0\longmapsto
 \ket x\ket{x+y\bmod 2^q}\ket0
\]
with $O(q)$ Toffoli, CNOT, and $X$ gates. 
Each Toffoli gate admits
an exact decomposition into a constant number of Clifford+$T$
gates~\cite[Fig.~1]{SM09}. Running the circuit backwards gives
modular subtraction.

For $a\in\Z$, we define the modular shift $T_a$ and the phase
gradient $Z_a$ by
\begin{equation}\label{eq:weyl}
 T_a\ket x\coloneqq\ket{x+a\bmod 2^q},\qquad
 Z_a\ket x\coloneqq e^{2\pi iax/2^q}\ket x.
\end{equation}
When $a$ is known, we implement $T_a$ by preparing
$\ket{a\bmod 2^q}$ in a reusable $q$-qubit register and using it
as the first input to the adder.
To implement $Z_a$, we apply the single-qubit phase gate
$P_\theta\coloneqq\diag(1,e^{i\theta})$ to each qubit $j$ with
$\theta=2\pi a2^j/2^q$. The phases multiply to $e^{2\pi iax/2^q}$
by the binary expansion of $x$.

\paragraph{Measuring in the Fourier basis.}
As Griffiths and Niu~\cite{GN96} showed, we can measure in the
Fourier basis using only adaptive single-qubit measurements,
without applying the full inverse QFT. We use this procedure
both to implement the block QFT (Figure~\ref{fig:coupling}(b))
and to read out the checks (Figure~\ref{fig:check-arithmetic}(a)).
To see how we can read off the bits of $t=\sum_{k=0}^{q-1}2^kt_k$
one at a time, write
\[
 F_{2^q}\ket t=\bigotimes_{j=0}^{q-1}
 \frac{\ket0_j+e^{2\pi it/2^{q-j}}\ket1_j}{\sqrt2}.
\]
The relative phase on qubit $q-1$ is $(-1)^{t_0}$, so measuring
it in the $X$ basis gives $t_0$. More generally, at step $k$ we
already know $r_k\coloneqq t\bmod 2^k$ from the previous outcomes.
We remove its contribution to the phase of qubit $q-1-k$ and
apply a Hadamard gate to obtain $t_k$,
\begin{equation}\label{eq:local-measurement}
 \frac{\ket0+e^{2\pi it/2^{k+1}}\ket1}{\sqrt2}
 \xrightarrow{\ P_{-2\pi r_k/2^{k+1}}\ }
 \frac{\ket0+(-1)^{t_k}\ket1}{\sqrt2}
 \xrightarrow{\ H\ }\ket{t_k}.
\end{equation}
We then measure this qubit in the computational basis.
For outcome $t$, the single-qubit measurement bras combine to
give $\bra t F_{2^q}^\dagger$, so the procedure also gives the
correct conditional state on any registers entangled with the
input. We use at most one phase gate, one Hadamard gate and one
measurement per qubit, with no auxiliary qubits.

\section{Approximate QFT with ideal resource states}\label{sec:implementation}\label{sec:blocks}

In this section, we show how to approximate the $n$-qubit QFT with
$O(n)$ quantum operations given ideal Fourier Choi states.
For inverse-polynomial accuracy we will choose a block size
$b=\Theta(\log n)$, but the construction works for any $1\le b\le n$.
We divide the input, from most to least significant qubit, into
$L\coloneqq\lceil n/b\rceil$ blocks $A_1,\ldots,A_L$ of widths
$a_i\coloneqq b$ for $i<L$ and $a_L\coloneqq n-(L-1)b$.

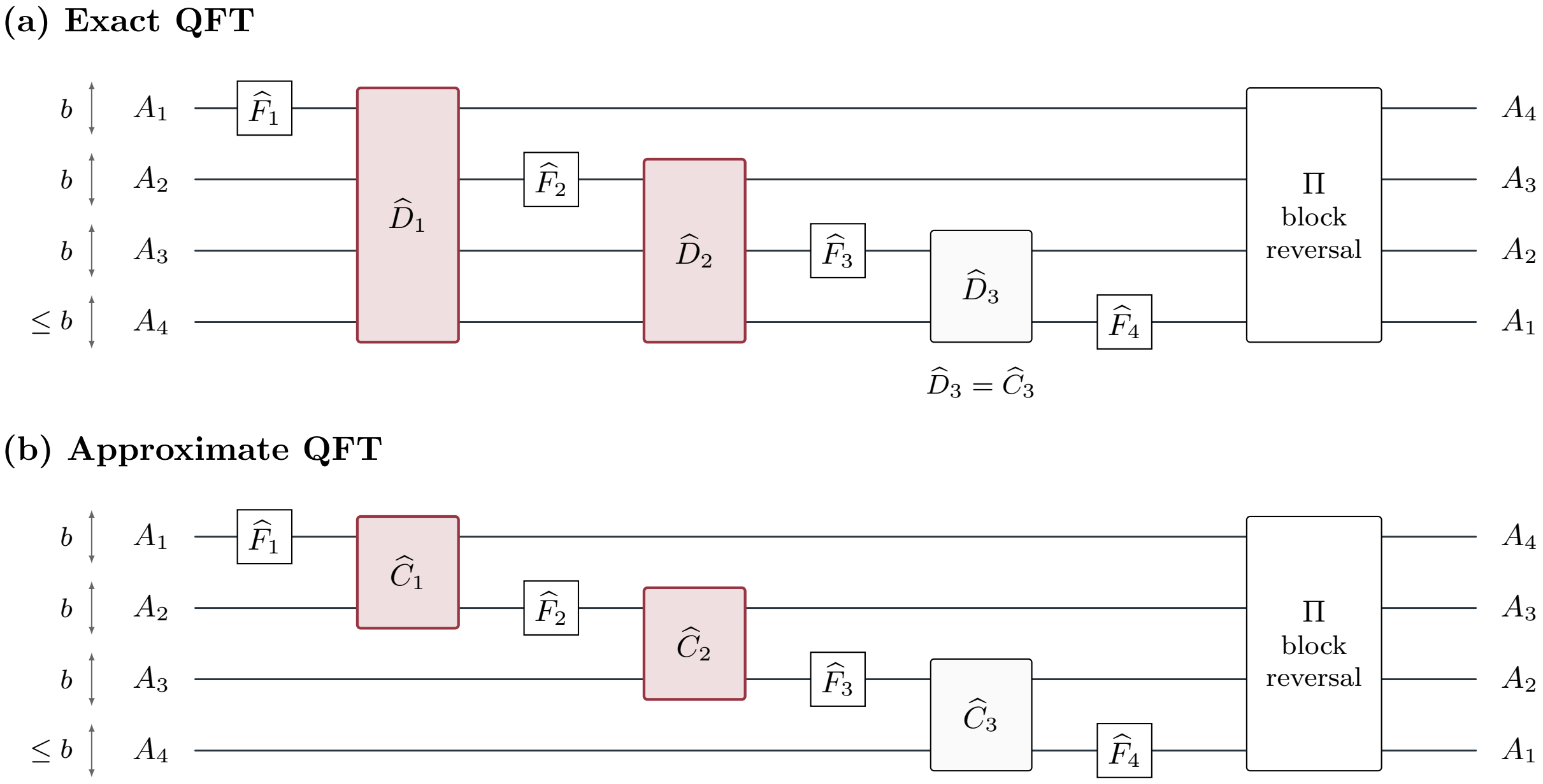
\begin{figure}[!htbp]
\centering
\makebox[\linewidth][c]{%
\begin{tikzpicture}[x=0.96cm,y=0.74cm,
 every node/.style={font=\small},
 qwire/.style={qft wire},
 cwire/.style={densely dashed,-{Latex[length=1.5mm]},line width=0.55pt},
 box/.style={draw,fill=white,minimum height=0.56cm,inner sep=3pt},
 smallbox/.style={draw,fill=white,minimum height=0.46cm,inner sep=2pt},
 joint/.style={draw,fill=black!2,rounded corners=1pt,inner sep=3pt},
 changed/.style={draw=qftPhase,fill=qftPhase!16,line width=0.8pt},
 every path/.style={line cap=round}]

\node[anchor=south west,inner sep=0pt,font=\normalsize\bfseries] at (-1.10,0.95) {(a) Exact QFT};
\foreach \yy/\lab/\width in {0/A_1/b,-1/A_2/b,-2/A_3/b,-3/A_4/{\le b}}{
 \draw[{Latex[length=0.85mm,width=0.65mm]}-{Latex[length=0.85mm,width=0.65mm]},
  draw=black!60,line width=0.4pt]
  (-0.12,\yy-0.38)--(-0.12,\yy+0.38);
 \node[anchor=east,inner sep=0pt,font=\footnotesize] at (-0.32,\yy) {$\width$};
 \node[anchor=east] at (0.85,\yy) {$\lab$};
 \draw[qwire] (1,\yy)--(14.85,\yy);
}
\node[box] at (1.75,0) {$\widehat F_1$};
\node[joint,changed,minimum width=1.05cm,minimum height=2.64cm] at (3.3,-1.5) {$\widehat D_1$};
\node[box] at (4.85,-1) {$\widehat F_2$};
\node[joint,changed,minimum width=1.05cm,minimum height=1.90cm] at (6.4,-2.0) {$\widehat D_2$};
\node[box] at (7.95,-2) {$\widehat F_3$};
\node[joint,minimum width=1.05cm,minimum height=1.16cm] at (9.5,-2.5) {$\widehat D_3$};
\node[anchor=north,font=\footnotesize] at (9.5,-3.48)
 {$\widehat D_3=\widehat C_3$};
\node[box] at (11.05,-3) {$\widehat F_4$};
\node[joint,fill=white,minimum width=1.40cm,minimum height=2.64cm,align=center]
 at (13.1,-1.5) {$\Pi$\\[-1pt]\footnotesize block\\[-1pt]\footnotesize reversal};
\foreach \yy/\lab in {0/A_4,-1/A_3,-2/A_2,-3/A_1}{
 \node[anchor=west] at (15.0,\yy) {$\lab$};
}
\begin{scope}[yshift=-4.45cm]
\node[anchor=south west,inner sep=0pt,font=\normalsize\bfseries] at (-1.10,0.95) {(b) Approximate QFT};

\foreach \yy/\lab/\width in {0/A_1/b,-1/A_2/b,-2/A_3/b,-3/A_4/{\le b}}{
 \draw[{Latex[length=0.85mm,width=0.65mm]}-{Latex[length=0.85mm,width=0.65mm]},
  draw=black!60,line width=0.4pt]
  (-0.12,\yy-0.38)--(-0.12,\yy+0.38);
 \node[anchor=east,inner sep=0pt,font=\footnotesize] at (-0.32,\yy) {$\width$};
 \node[anchor=east] at (0.85,\yy) {$\lab$};
 \draw[qwire] (1,\yy)--(14.85,\yy);
}
\node[box] at (1.75,0) {$\widehat F_1$};
\node[joint,changed,minimum width=1.05cm,minimum height=1.16cm] at (3.3,-0.5) {$\widehat C_1$};
\node[box] at (4.85,-1) {$\widehat F_2$};
\node[joint,changed,minimum width=1.05cm,minimum height=1.16cm] at (6.4,-1.5) {$\widehat C_2$};
\node[box] at (7.95,-2) {$\widehat F_3$};
\node[joint,minimum width=1.05cm,minimum height=1.16cm] at (9.5,-2.5) {$\widehat C_3$};
\node[box] at (11.05,-3) {$\widehat F_4$};
\node[joint,fill=white,minimum width=1.40cm,minimum height=2.64cm,align=center]
 at (13.1,-1.5) {$\Pi$\\[-1pt]\footnotesize block\\[-1pt]\footnotesize reversal};
\foreach \yy/\lab in {0/A_4,-1/A_3,-2/A_2,-3/A_1}{
 \node[anchor=west] at (15.0,\yy) {$\lab$};
}
\end{scope}
\end{tikzpicture}%
}
\caption{Exact and approximate QFTs on four blocks
(Lemma~\ref{lem:implementation}). Red shading
marks the couplings we modify. For instance, $\widehat D_1$ in
Eq.~\eqref{eq:full-phase-coupling} couples $A_1$ to $A_2,A_3,A_4$,
whereas $\widehat C_1$ in Eq.~\eqref{eq:adjacent-phase-coupling}
couples it only to $A_2$. The last coupling is unchanged since
only $A_4$ follows $A_3$.
Figure~\ref{fig:coupling} shows how we implement the block QFTs
and phase couplings in (b).}
\label{fig:implementation}
\end{figure}

In Appendix~\ref{app:subroutines}, we show that the exact QFT admits
the block decomposition depicted in Figure~\ref{fig:implementation}(a),
namely
\begin{equation}\label{eq:full-block-circuit-product}
 F_{2^n}=\Pi\widehat F_L\widehat D_{L-1}\widehat F_{L-1}
 \cdots\widehat D_1\widehat F_1,
\end{equation}
where $\widehat F_i\coloneqq F_{2^{a_i}}$ is the QFT on $A_i$,
$\widehat D_i$ couples the transformed block $A_i$ to all subsequent
blocks and $\Pi$ reverses the block order while preserving the bit
order within each block. The rightmost operator acts first.

For $i<L$, let $x$ and $v$ label the computational basis states
of the transformed block $A_i$ and the remaining $q_i\coloneqq n-ib$
qubits, respectively. We define the phase coupling by
\begin{equation}\label{eq:full-phase-coupling}
 \widehat D_i\ket{x,v}_{A_i,A_{i+1}\cdots A_L}
 \coloneqq e^{2\pi i(x/2^{a_i})(v/2^{q_i})}\ket{x,v}_{A_i,A_{i+1}\cdots A_L}.
\end{equation}
To obtain the approximate QFT in Figure~\ref{fig:implementation}(b),
we couple $A_i$ only to its neighbor $A_{i+1}$. Writing $y$ for
the integer encoded in $A_{i+1}$, we replace $\widehat D_i$ by
\begin{equation}\label{eq:adjacent-phase-coupling}
 \widehat C_i\ket{x,y}_{A_i,A_{i+1}}
 \coloneqq e^{2\pi i(x/2^{a_i})(y/2^{a_{i+1}})}\ket{x,y}_{A_i,A_{i+1}}.
\end{equation}
This leaves the last coupling unchanged because $y=v$, while for
each earlier coupling $A_{i+1}$ holds the $b$ most significant bits
of $v$, so replacing $v/2^{q_i}$ by $y/2^b$ changes the phase
angle by at most $2\pi\,2^{-b}$.
The resulting circuit is
\begin{equation}\label{eq:block-circuit-product}
 U_{n,b}\coloneqq\Pi\widehat F_L\widehat C_{L-1}\widehat F_{L-1}
 \cdots\widehat C_1\widehat F_1.
\end{equation}

\begin{figure}[!htbp]
\centering
\begin{tikzpicture}[x=1cm,y=1cm,
 every node/.style={font=\small},
 qwire/.style={qft wire},
 cwire/.style={qft classical},
 gate/.style={qft gate},
 abstract/.style={draw,fill=white,minimum height=0.56cm,inner sep=3pt},
 joint/.style={draw=qftPhase,fill=qftPhase!16,rounded corners=1pt,inner sep=3pt},
 stage/.style={qft stage},
 every path/.style={line cap=round}]
\begin{scope}[xshift=1.25cm]
\node[anchor=west,font=\normalsize\bfseries] at (-1.25,1.95) {(a) Phase coupling $\widehat C_i$};
\begin{scope}[xshift=-0.45cm]
\draw[qwire] (-0.30,0)--(1.35,0);
\draw[qwire] (-0.30,-0.85)--(1.35,-0.85);
\node[joint,minimum width=0.85cm,minimum height=1.35cm] at (0.60,-0.425) {$\widehat C_i$};
\node[font=\large] at (1.62,-0.425) {$=$};
\end{scope}
\begin{scope}[xshift=0.25cm]
\draw[qft interaction]
 (3.55,-3.08) rectangle (8.85,0.78);
\node[stage,text=qftPhase] at (4.95,1.32) {Modular\\addition};
\node[stage,text=qftReadout] at (6.75,1.32) {Measure};
\node[stage,text=qftCorrect] at (8.30,1.32) {Correct};
\foreach \yy/\lab in {0/X,-0.85/Y,-1.8/R,-2.7/S}{
 \node[anchor=east] at (3.02,\yy) {$\lab$};
}
\draw[qwire] (3.12,0)--(10.55,0);
\draw[qwire] (3.12,-0.85)--(10.55,-0.85);
\draw[qwire] (3.12,-1.8)--(6.75,-1.8);
\draw[qwire] (3.12,-2.7)--(6.75,-2.7);
\draw[decorate,decoration={brace,mirror,amplitude=3pt}] (2.60,0.16)--(2.60,-1.01);
\node[anchor=east,font=\footnotesize] at (2.48,-0.425) {$\ket\psi$};
\draw[qwire] (4.45,0)--(4.45,-1.8);
\fill (4.45,0) circle (1.4pt);
\node[gate,minimum width=1.65cm,inner sep=2pt] at (4.45,-1.8) {$+2^{2b-d}X$};
\draw[qwire] (5.65,-0.85)--(5.65,-2.7);
\fill (5.65,-0.85) circle (1.4pt);
\node[gate] at (5.65,-2.7) {$+Y$};
\node[gate,qft meter] (cmr) at (6.75,-1.8) {\qftmeter{Z}};
\node[gate,qft meter] (cms) at (6.75,-2.7) {\qftmeter{Z}};
\node[gate,qft correction gate] (ccx) at (8.18,0) {$C_s^{(d)}$};
\node[gate,qft correction gate] (ccy) at (7.70,-0.85) {$C_r^{(2b)}$};
\node[align=center,font=\footnotesize,inner sep=2pt]
 (correctionlabel) at (10.05,0.70) {Local phase\\correction};
\draw[-{Latex[length=1.2mm]},draw=black!65,line width=0.45pt]
 (correctionlabel.west)--(8.18,0.70)--(ccx.north);
\draw[cwire] (cmr.east)--(7.70,-1.8)--(ccy.south);
\node[anchor=south,font=\footnotesize,inner sep=2pt] at (7.45,-1.80) {$r$};
\draw[cwire] (cms.east)--(8.65,-2.7)--(8.65,-0.43)--(8.18,-0.43)--(ccx.south);
\node[anchor=south,font=\footnotesize,inner sep=2pt] at (7.95,-2.70) {$s$};
\draw[decorate,decoration={brace,mirror,amplitude=3pt}] (2.60,-1.62)--(2.60,-2.88);
\node[anchor=east,font=\footnotesize] (choiresource) at (2.48,-2.25) {$\ket{F_{2b}}$};
\node[anchor=north,align=center,font=\footnotesize,inner sep=2pt]
 (choilabel) at (2.15,-3.15) {Fourier Choi state};
\draw[-{Latex[length=1.2mm]},draw=black!65,line width=0.45pt]
 (choilabel.north)--(choiresource.south);
\draw[decorate,decoration={brace,amplitude=3pt}] (10.68,0.16)--(10.68,-1.01);
\node[anchor=west] at (10.83,-0.425) {$\widehat C_i\ket\psi_{X\je{,}Y}$};

\end{scope}
\end{scope}
\begin{scope}[yshift=-6.80cm]
\node[anchor=west,font=\normalsize\bfseries] at (0,2.60) {(b) Block Fourier transform $\widehat F_i$};
\begin{scope}[xshift=-0.45cm]
\draw[qwire] (-0.30,0)--(1.35,0);
\node[abstract] at (0.60,0) {$\widehat F_i$};
\node[font=\large] at (1.62,0) {$=$};
\end{scope}
\begin{scope}[xshift=0.25cm]
\node[stage,text=qftPhase,text width=2.65cm] (ph) at (6.15,1.58) {Shared phase\\coupling};
\node[stage,text=qftReadout,text width=2.25cm] (mh) at (9.72,1.58) {Fourier\\measurement};
\node[stage,text=qftCorrect,text width=2.35cm] (oh) at (12.42,1.58) {Output\\correction};
\draw[qft interaction]
 (3.55,-3.68) rectangle (8.85,0.78);
\draw[qft readout]
 (9.04,-0.43) rectangle (10.39,0.78);
\draw[qft correction]
 (10.85,-2.12) rectangle (14.05,0.10);
\node[anchor=east] at (3.02,0) {$A_i:\;\ket\psi$};
\node[anchor=east] at (3.02,-1.35) {$B_i:\ket+^{\otimes a_i}$};
\node[anchor=east] at (3.02,-2.25) {$R$};
\node[anchor=east] at (3.02,-3.25) {$S$};
\draw[decorate,decoration={brace,mirror,amplitude=3pt}] (2.28,-2.07)--(2.28,-3.43);
\node[anchor=east,font=\footnotesize] at (2.16,-2.75) {$\ket{F_{2b}}$};
\draw[qwire] (3.12,0)--(9.72,0);
\draw[qwire] (3.12,-1.35)--(14.30,-1.35);
\draw[qwire] (3.12,-2.25)--(6.75,-2.25);
\draw[qwire] (3.12,-3.25)--(6.75,-3.25);
\draw[qwire] (4.45,0)--(4.45,-2.25);
\fill (4.45,0) circle (1.4pt);
\node[gate,minimum width=1.65cm,inner sep=2pt] at (4.45,-2.25) {$+2^{2b-a_i}A_i$};
\draw[qwire] (5.65,-1.35)--(5.65,-3.25);
\fill (5.65,-1.35) circle (1.4pt);
\node[gate] at (5.65,-3.25) {$+B_i$};
\node[gate,qft meter] (mr) at (6.75,-2.25) {\qftmeter{Z}};
\node[gate,qft meter] (ms) at (6.75,-3.25) {\qftmeter{Z}};
\node[gate,qft correction gate] (ca) at (8.18,0) {$C_s^{(a_i)}$};
\node[gate,qft correction gate] (cb) at (7.70,-1.35) {$C_r^{(2b)}$};
\draw[cwire] (mr.east)--(7.70,-2.25)--(cb.south);
\node[anchor=south,font=\footnotesize,inner sep=2pt] at (7.45,-2.25) {$r$};
\draw[cwire] (ms.east)--(8.65,-3.25)--(8.65,-0.55)--(8.18,-0.55)--(ca.south);
\node[anchor=south,font=\footnotesize,inner sep=2pt] at (7.95,-3.25) {$s$};
\node[gate,qft meter] (mf) at (9.72,0) {\qftmeter{F}};
\node[gate,qft correction gate,minimum height=0.60cm,minimum width=0.90cm] (shift) at (12.30,-1.35) {$T_{-t_i}$};
\node[align=center,font=\footnotesize,inner sep=2pt]
 (shiftlabel) at (12.30,-2.65) {Modular\\subtraction};
\draw[-{Latex[length=1.2mm]},draw=black!65,line width=0.45pt]
 (shiftlabel.north)--(shift.south);
\draw[cwire] (mf.east)--(10.52,0)--(10.52,-0.75)--(12.30,-0.75)--(shift.north);
\node[anchor=south,font=\footnotesize,inner sep=2pt] at (11.95,-0.75) {$t_i$};
\node[anchor=west,inner sep=1pt] at (14.42,-1.35) {$\widehat F_i\ket\psi$};
\end{scope}
\end{scope}
\end{tikzpicture}
\caption{Phase coupling and block QFT (Lemma~\ref{lem:implementation}).
In each panel, $R$ and $S$ hold one copy of $\ket{F_{2b}}$.
The $Z$ and $F$ meters denote measurements in the computational
and Fourier bases, respectively, and dashed arrows indicate
classical feedforward.
(a) We couple the output $X\coloneqq B_i$ of the QFT on $A_i$ to
$Y\coloneqq A_{i+1}$ using $d\coloneqq a_i+a_{i+1}$. The outcomes
$r,s$ determine the local corrections, where
$C_z^{(h)}\ket x=e^{2\pi izx/2^h}\ket x$.
(b) We use the same circuit with $X=A_i$, $Y=B_i$ and $d=a_i$,
then measure $A_i$ in the Fourier basis and subtract the outcome
$t_i$ from $B_i$.}
\label{fig:coupling}
\end{figure}
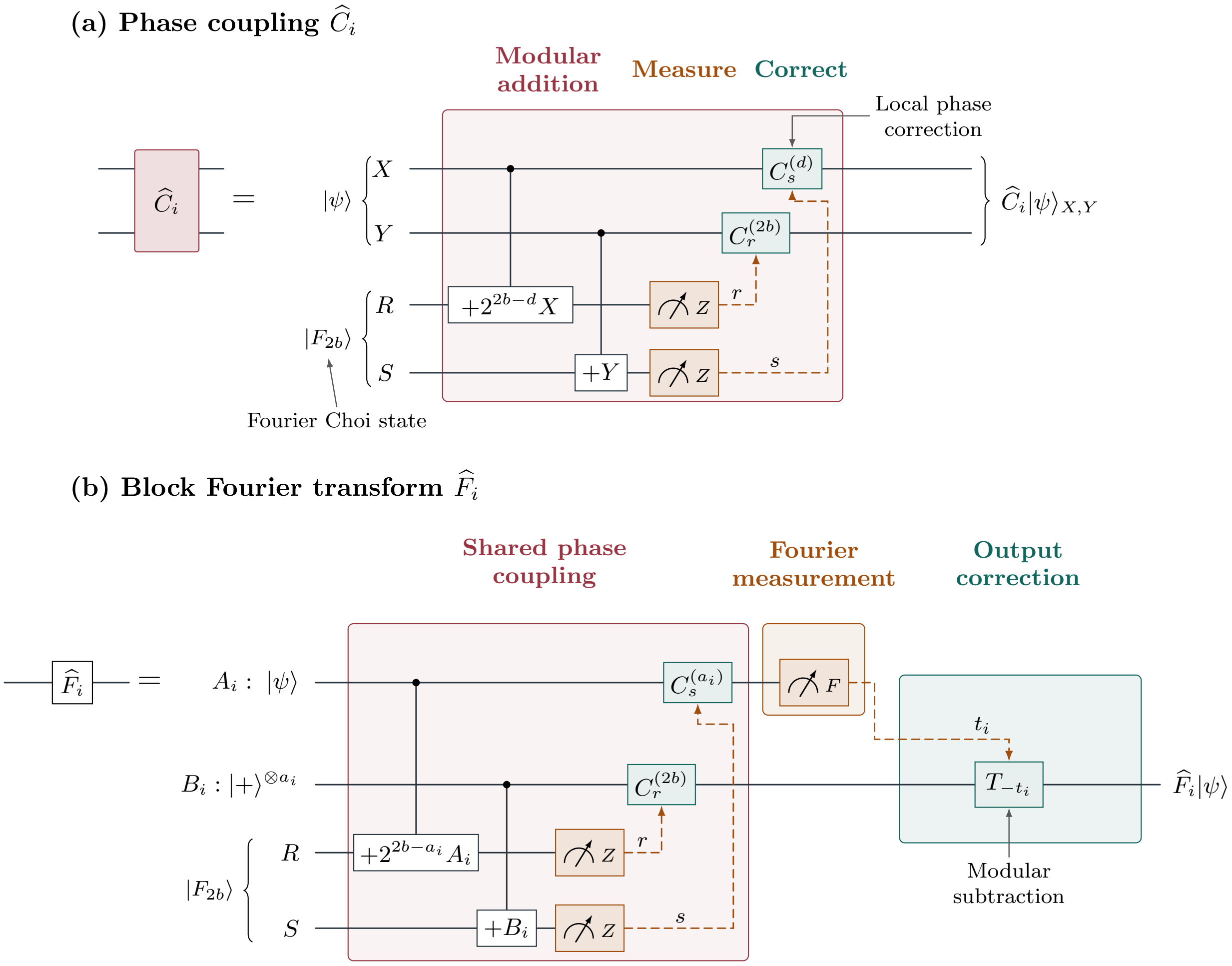

To implement both $\widehat F_i$ and $\widehat C_i$, we use the
\emph{Fourier Choi state} $\ket{F_p}$, defined by applying the
$p$-qubit QFT to one half of a maximally entangled state,
\begin{equation}\label{eq:Omega-intro}
 \ket{F_p}\coloneqq(I\otimes F_{2^p})\ket{\Omega_p}
 =2^{-p}\sum_{r,s=0}^{2^p-1}e^{2\pi irs/2^p}\ket r\ket s,
 \qquad
 \ket{\Omega_p}\coloneqq 2^{-p/2}\sum_{r=0}^{2^p-1}\ket r\ket r.
\end{equation}
For $p\coloneqq 2b$, a single ideal copy of $\ket{F_p}$ suffices to
implement either the phase coupling $\widehat C_i$ or the block
QFT $\widehat F_i$.
In Figure~\ref{fig:coupling}(a), we transfer the phase in
Eq.~\eqref{eq:Omega-intro} to two neighboring blocks, up to local corrections.
In Figure~\ref{fig:coupling}(b), we use the same circuit to couple
$A_i$ to an auxiliary register $B_i$ and thereby implement the block
QFT by gate teleportation~\cite{GC99,ZLC00,EJPP00}.

\Needspace{12\baselineskip}
The following lemma, proved in Appendix~\ref{app:subroutines},
bounds the error from omitting the couplings between nonadjacent
blocks and the cost of implementing $U_{n,b}$.

\begin{lemma}[Approximation error and implementation cost]\label{lem:implementation}
For any block size $1\le b\le n$, the truncated circuit $U_{n,b}$
in Figure~\ref{fig:implementation}(b) satisfies
\begin{equation}\label{eq:block-approximation}
 \|U_{n,b}-F_{2^n}\|_{\rm op}
 \le2\pi\max\{L-2,0\}\,2^{-b}.
\end{equation}
In particular, for a target operator-norm error $0<\eps_{\rm outer}\le1$,
it suffices to take
$b\coloneqq\min\{n,\lceil\log_2(2\pi n/\eps_{\rm outer})\rceil\}$.

The circuits in Figure~\ref{fig:coupling} implement each $\widehat F_i$
and each $\widehat C_i$ exactly with one ideal copy of $\ket{F_{2b}}$
and $O(b)$ elementary quantum operations. For the $L$ block QFTs and
$L-1$ couplings, we thus use $Q\coloneqq2L-1$ copies and $O(n)$
elementary quantum operations in total, including the final block
reversal. We need $O(b)$ reusable qubits in addition to those holding
the input and the resource states.
\end{lemma}

\setlength{\abovedisplayskip}{6pt plus 2pt minus 2pt}
\setlength{\belowdisplayskip}{6pt plus 2pt minus 2pt}
\setlength{\belowdisplayshortskip}{4pt plus 2pt minus 1pt}

\section{Preparing the resource states}\label{sec:preparation}\label{sec:breeding}
By Lemma~\ref{lem:implementation}, we can implement the approximate
QFT with $O(n)$ quantum operations given $Q=2\lceil n/b\rceil-1$
ideal copies of $\ket{F_p}$, where $p=2b$. Preparing these copies
with the standard exact QFT circuit, however, would cost
$\Theta(p^2)$ gates per copy, hence $\Theta(Qp^2)=\Theta(nb)$ in total.
We now show how to prepare all $Q$ copies to the required accuracy
by correcting imperfect copies in batches. For the block size
$b=O(\log(n/\eps))$ chosen in Section~\ref{sec:mainproofs}, this
takes $O(n+\log^3(n/\eps))$ quantum operations.

\Needspace{10\baselineskip}
\begin{lemma}[Joint preparation of Fourier Choi states]\label{lem:preparation}
For any $0<\eps<1$ and $1\le b\le n$, we can prepare the $Q$
copies required by Lemma~\ref{lem:implementation} so that their
joint state $\rho_Q$ satisfies
\begin{equation}\label{eq:joint-preparation-error}
 \tnorm{\rho_Q-\phi_p^{\otimes Q}}\le\eps/4,
 \qquad \phi_p\coloneqq\rhok p.
\end{equation}
By preparing the copies in batches of $m=\Theta(\log(n/\eps))$
and supplying them to the QFT as they become available
(Figures~\ref{fig:raw-preparation} and~\ref{fig:factory}), we use
$O(n+b^2\log(n/\eps))$ elementary quantum operations and
$O(b\log(n/\eps))$ auxiliary qubits.
\end{lemma}

To prove Lemma~\ref{lem:preparation} in Section~\ref{sec:proof-preparation},
we first show how to prepare imperfect copies with $O(p)$ gates
each (Section~\ref{sec:raw-preparation}), then how to correct
$m$ of them using $m/2$ ideal copies of $\ket{F_p}$ as \emph{checks}
(Section~\ref{sec:syndrome}), and finally how to bound the joint
error when we use half of each corrected batch for the QFT and
recycle the other half as checks (Section~\ref{sec:repeated-production}).
\je{We note that our procedure is 
conceptually similar to entanglement
breeding~\cite{BDSW96,VW03}, as well as to magic-state distillation
and injection~\cite{BK05,BH12} and collective resource
preparation~\cite{Kre23,HKW25}.}

\subsection{Preparing imperfect Fourier Choi states}\label{sec:raw-preparation}
Here we first truncate the circuit that prepares $\ket{F_p}$,
then show how randomization lets us describe the error on each
copy by two $p$-bit labels, and finally note that consecutive
bits in either label rarely differ (a property we use in
Section~\ref{sec:syndrome} to recover both labels and thus
restore $\ket{F_p}$ at low cost).

\par\medskip\noindent\textbf{Truncating the phase circuit.}
To prepare $\ket{F_p}$ exactly, we initialize both registers in
$\ket+^{\otimes p}$ and give each basis state $\ket{x,y}$ the
phase $e^{2\pi ixy/2^p}$ (Eq.~\eqref{eq:Omega-intro}). Expanding
$xy=\sum_{i,j=0}^{p-1}2^{i+j}x_i y_j$, we see that the bits
$x_i$ and $y_j$ contribute a controlled phase of angle
$\theta_{i,j}\coloneqq2\pi 2^{i+j-p}$, which is a multiple of
$2\pi$ whenever $i+j\ge p$.

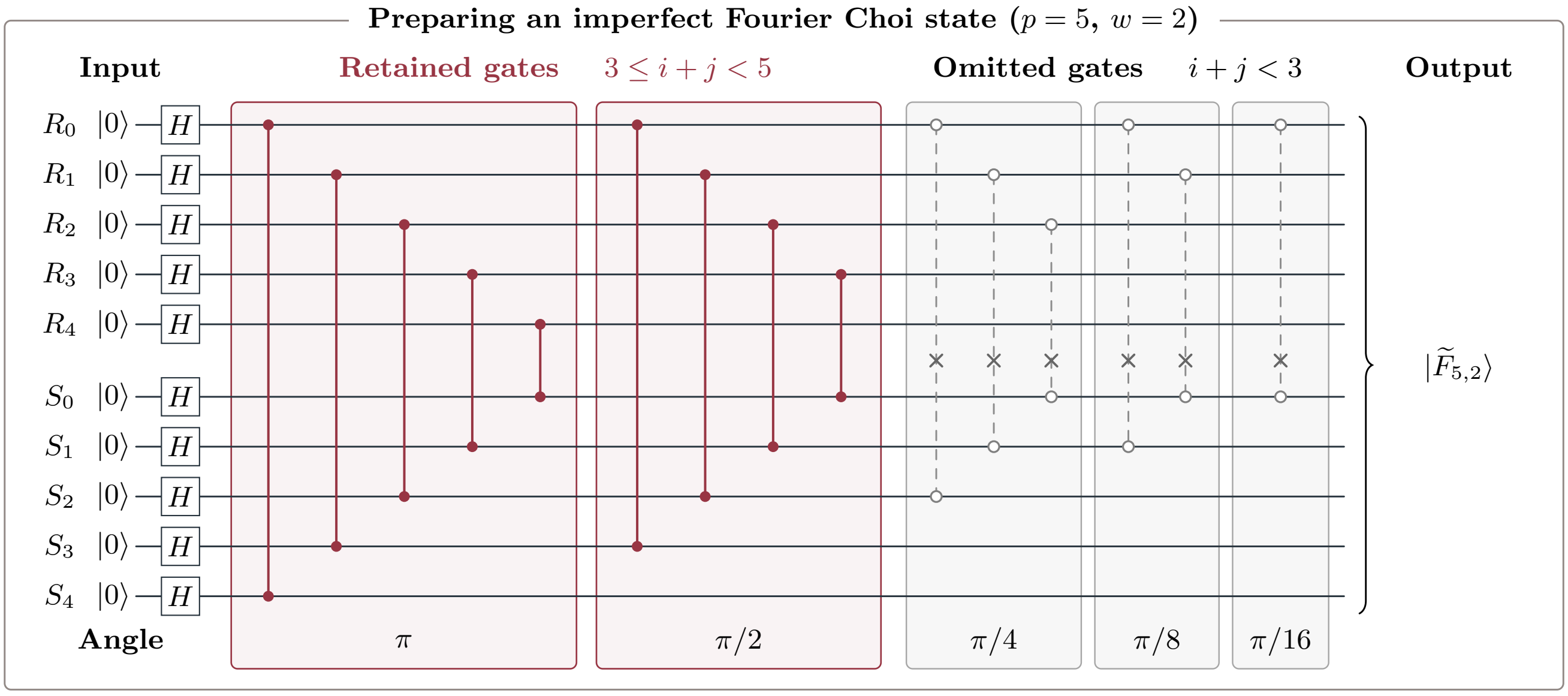
\begin{figure}[!htbp]
\centering
\begin{tikzpicture}[x=1cm,y=1cm,
 every node/.style={font=\small},
 every path/.style={line cap=round},
 gate/.style={qft gate,minimum height=0.42cm,minimum width=0.42cm,inner sep=1pt},
 retained/.style={qft interaction,line width=0.5pt},
 omitted/.style={draw=black!35,fill=black!3,
                 rounded corners=2pt,line width=0.45pt}]
 \draw[qft frame] (0,-0.93) rectangle (17.20,6.45);
 \node[qft title]
   at (8.60,6.45) {Preparing an imperfect Fourier Choi state ($p=5$, $w=2$)};
 \node[qft stage] at (1.28,5.91) {Input};
 \node[qft stage,text=qftPhase] at (6.08,5.91) {Retained gates \quad $3\le i+j<5$};
 \node[qft stage] at (12.28,5.91) {Omitted gates \quad $i+j<3$};
 \node[qft stage] at (16.05,5.91) {Output};
 \node[qft stage] at (1.28,-0.40) {Angle};
 \foreach \leftx/\rightx/\kind/\anglelabel in
   {2.50/6.31/retained/{\pi},6.53/9.67/retained/{\pi/2},
    9.95/11.88/omitted/{\pi/4},12.03/13.40/omitted/{\pi/8},
    13.55/14.61/omitted/{\pi/16}} {
   \draw[\kind] (\leftx,-0.70) rectangle (\rightx,5.55);
   \node[inner sep=0pt] at ({(\leftx+\rightx)/2},-0.40) {$\anglelabel$};
 }
 \foreach \i in {0,...,4} {
   \foreach \reg/\topline in {R/5.30,S/2.30} {
     \pgfmathsetmacro{\yy}{\topline-0.55*\i}
     \node at (0.61,\yy) {$\reg_{\i}$};
     \node[inner sep=0pt] at (1.20,\yy) {$\ket0$};
     \draw[qft wire] (1.45,\yy)--(14.78,\yy);
     \node[gate] at (1.94,\yy) {$H$};
   }
 }
 \foreach \k/\startx/\stepx in
   {4/2.91/0.75,3/6.98/0.75,2/10.28/0.635,1/12.40/0.63,0/14.08/0} {
   \foreach \i in {0,...,\k} {
     \pgfmathsetmacro{\xx}{\startx+\stepx*\i}
     \pgfmathsetmacro{\ry}{5.30-0.55*\i}
     \pgfmathsetmacro{\sy}{2.30-0.55*(\k-\i)}
     \ifnum\k>2
       \draw[qft wire,draw=qftPhase,line width=0.75pt] (\xx,\ry)--(\xx,\sy);
       \fill[qftPhase] (\xx,\ry) circle[radius=1.7pt]
                            (\xx,\sy) circle[radius=1.7pt];
     \else
       \draw[qft wire,draw=black!45,dashed] (\xx,\ry)--(\xx,\sy);
       \draw[draw=black!50,fill=white,line width=0.6pt]
         (\xx,\ry) circle[radius=1.7pt] (\xx,\sy) circle[radius=1.7pt];
       \draw[draw=black!60,line width=0.7pt]
         ({\xx-0.065},2.635)--({\xx+0.065},2.765)
         ({\xx-0.065},2.765)--({\xx+0.065},2.635);
     \fi
   }
 }
 \draw[decorate,decoration={brace,amplitude=4pt},line width=0.55pt]
   (14.95,5.39)--(14.95,-0.09);
 \node at (16.05,2.65) {$\ket{\widetilde F_{5,2}}$};
\end{tikzpicture}
\caption{Truncating the phase circuit for $p=5$ and $w=2$
(Lemma~\ref{lem:raw}). The controlled phase gates commute, so
we group them by angle. We keep the nine rotations of angle $\pi$
or $\pi/2$ (solid lines) and omit the six smaller ones (dashed
lines). Twirling the output as in Eq.~\eqref{eq:twirled} gives
$\rho_{5,2}$. We use $w=2$ for illustration and choose $w$
in Section~\ref{sec:repeated-production} so that decoding succeeds
with high probability.}
\label{fig:raw-preparation}
\end{figure}

For an integer $w\ge1$, we keep only the gates with
$p-w\le i+j<p$ (Figure~\ref{fig:raw-preparation}). We can thus
write the exact and truncated Fourier Choi states as
\begin{equation}\label{eq:imperfect-state}
\begin{aligned}
 \ket{F_p}
 &=2^{-p}\sum_{x,y=0}^{2^p-1}
 \exp\!\left(i\!\sum_{\substack{0\le i,j<p\\i+j<p}}
             \theta_{i,j}x_i y_j\right)\ket{x,y},\\
 \ket{\widetilde F_{p,w}}
 &\coloneqq 2^{-p}\sum_{x,y=0}^{2^p-1}
 \exp\!\left(i\!\sum_{\substack{0\le i,j<p\\p-w\le i+j<p}}
             \theta_{i,j}x_i y_j\right)\ket{x,y}.
\end{aligned}
\end{equation}
The truncated circuit uses at most $w$ rotations per qubit,
hence $O(pw)$ elementary gates, and is exact for $w\ge p$.
Keeping $w$ fixed reduces the cost to $O(p)$ gates, but
$\ket{\widetilde F_{p,w}}$ need not be close to $\ket{F_p}$
for large $p$.

\par\medskip\noindent\textbf{Phase and shift errors.}
We expand $\ket{\widetilde F_{p,w}}$ in a basis whose elements
we can convert into $\ket{F_p}$ by a phase correction followed
by a modular shift.
Writing $M\coloneqq2^p$ and $\omega\coloneqq e^{2\pi i/M}$, we
use the operators in Eq.~\eqref{eq:weyl} to define the state
\je{vector} with phase label $u$ and shift label $v$ by
\begin{equation}\label{eq:resource-basis}
 \ket{F_{u,v}}
 \coloneqq(I\otimes Z_uT_v)\ket{F_p}
 =M^{-1}\sum_{x,y=0}^{M-1}\omega^{xy-vx+uy}\ket{x,y},
 \quad 0\le u,v<M.
\end{equation}
Knowing $u$ and $v$, we can recover $\ket{F_p}$ by applying
$Z_{-u}$ followed by $T_{-v}$ to the second register.
The $M^2$ \je{state vectors} $\ket{F_{u,v}}$ form an orthonormal
basis (Appendix~\ref{app:raw}), so we can write
\begin{equation}\label{eq:raw-expansion}
 \ket{\widetilde F_{p,w}}
 =\sum_{u,v=0}^{M-1}c_{u,v}\ket{F_{u,v}},\qquad
 c_{u,v}\coloneqq\langle F_{u,v}\vert\widetilde F_{p,w}\rangle.
\end{equation}

To treat $u$ and $v$ as classical error labels, we turn the
superposition in \je{Eq.}~\eqref{eq:raw-expansion} into a mixture
by \emph{twirling}. We choose $\lambda,\nu\in\{0,\ldots,M-1\}$
independently and uniformly and apply
$W_{\lambda,\nu}\coloneqq(Z_\nu\otimes T_\nu)(T_\lambda\otimes Z_\lambda)$.
This choice leaves $\ket{F_p}$ unchanged and gives each
$\ket{F_{u,v}}$ a phase $\omega^{\lambda v-\nu u}$
(Eq.~\eqref{eq:resource-basis}). For distinct pairs of labels,
the relative phase averages to zero, so discarding $\lambda$ and
$\nu$ removes all off-diagonal terms and gives
\begin{equation}\label{eq:twirled}
 \rho_{p,w}
 \coloneqq\mathbb E_{\lambda,\nu}\!\left[
 W_{\lambda,\nu}\ket{\widetilde F_{p,w}}\bra{\widetilde F_{p,w}}W_{\lambda,\nu}^\dagger
 \right]
 =\sum_{u,v=0}^{M-1}P(u,v)\ket{F_{u,v}}\bra{F_{u,v}},
 \quad
 P(u,v)\coloneqq|c_{u,v}|^2.
\end{equation}
We can thus think of preparing a batch of 
$m$ copies of $\rho_{p,w}$
as drawing $m$ pairs of \emph{error 
labels} $(u,v)$ independently
from $P$ and preparing the corresponding states $\ket{F_{u,v}}$.
Our goal in Section~\ref{sec:syndrome} 
is to recover these unknown
labels jointly and restore each copy to $\ket{F_{0,0}}=\ket{F_p}$.

To recover either label, it suffices to know where its bits
change. Reading from right to left, we compare the first bit
with zero and each subsequent bit with the preceding one.
We call each change a \emph{transition}. For instance, for $p=6$,
the label $u=(111100)_2$ has just one transition, at the third
bit from the right.
The key observation is that, for sufficiently large $w$, only
a small fraction of the $m$ phase labels and a small fraction
of the $m$ shift labels typically undergo a transition at any
given bit position.

\Needspace{8\baselineskip}
\begin{lemma}[Imperfect states and transition bounds]\label{lem:raw}
For integers $p,w\ge1$, the truncated phase circuit illustrated in
Figure~\ref{fig:raw-preparation}, followed by the twirling in
Eq.~\eqref{eq:twirled}, prepares $\rho_{p,w}$ with $O(pw)$
elementary gates and $O(p)$ auxiliary qubits.

For any fixed $0<\tau<1$, we can choose constants $w_0\ge1$ and
$\kappa>0$ such that, with probability at least $1-2p e^{-\kappa m}$,
a batch of $m$ independently prepared copies of $\rho_{p,w_0}$ has
at most $\tau m$ transitions among the phase labels and at most
$\tau m$ among the shift labels at every bit position.
\end{lemma}

The key observation behind Lemma~\ref{lem:raw} is that, although
the total angle of the omitted rotations can grow with $p$, flipping
a single bit in either register of a computational-basis state changes
this angle by at most $2\pi 2^{-w}$. In Appendix~\ref{app:raw}, we use
this observation to show that the probability of a transition at any
given bit position can be made arbitrarily small by increasing $w$,
independently of $p$.

\subsection{Correcting a batch with ideal checks}\label{sec:syndrome}

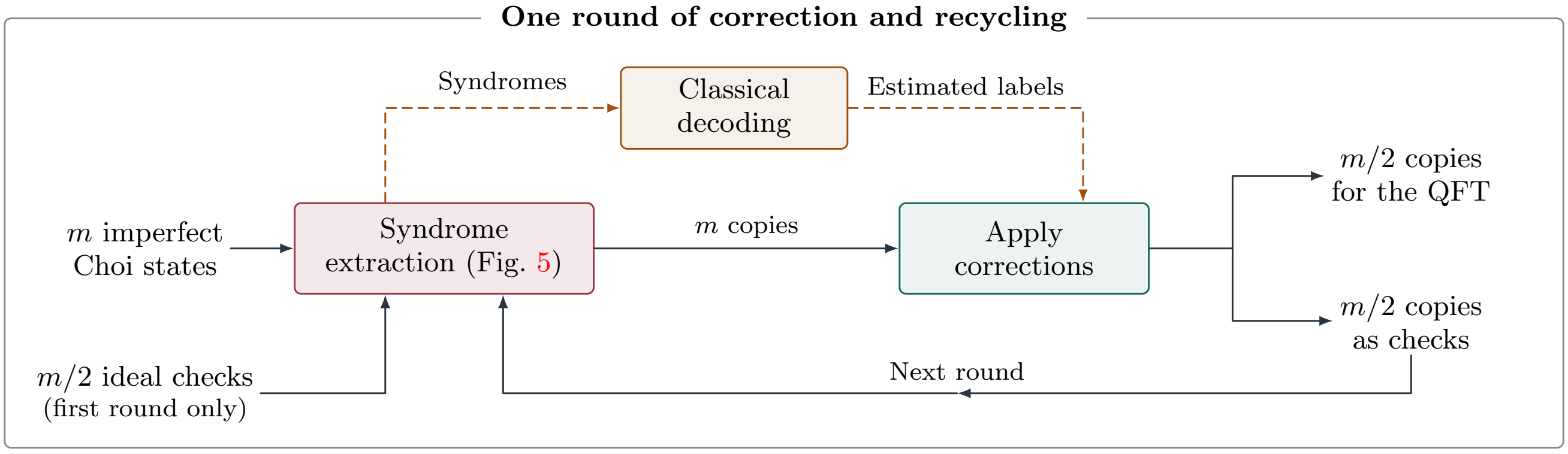
\begin{figure}[!htbp]
\centering
\begin{tikzpicture}[x=1cm,y=1cm,
 every node/.style={font=\small,align=center},
 every path/.style={line cap=round,line join=round},
 box/.style={minimum height=1.00cm,inner sep=3pt,line width=0.55pt},
 lab/.style={inner sep=2pt},
 flow label/.style={font=\footnotesize,inner sep=2pt},
 quantum/.style={qft wire,-{Latex[length=1.5mm]}}]
 \draw[qft frame] (0,-2.20) rectangle (17.20,2.54);
 \node[qft title]
   at (8.60,2.54) {One round of correction and recycling};
 \node[lab] (raw) at (1.55,0) {$m$ imperfect\\Choi states};
 \node[box,qft interaction,fill=qftPhase!11,minimum width=3.30cm] (checks) at (4.85,0)
   {Syndrome\\extraction (Fig.~\ref{fig:check-arithmetic})};
 \node[box,qft correction,minimum width=2.75cm] (correct) at (11.25,0)
   {Apply\\corrections};
 \node[box,qft readout,minimum width=2.50cm,minimum height=0.90cm]
   (decoder) at (8.05,1.55) {Classical\\decoding};
 \draw[quantum] (raw.east) -- (checks.west);
 \draw[quantum] (checks.east) -- node[flow label,above=1pt] {$m$ copies} (correct.west);
 \draw[qft classical] ([xshift=-0.65cm]checks.north) |-
   node[pos=0.75,flow label,above=2pt] {Syndromes} (decoder.west);
 \draw[qft classical] (decoder.east) -|
   node[pos=0.25,flow label,above=2pt] {Estimated labels}
   ([xshift=0.65cm]correct.north);
 \coordinate (split) at (13.55,0);
 \node[lab] (export) at (15.52,0.80) {$m/2$ copies\\for the QFT};
 \node[lab] (replace) at (15.52,-0.80) {$m/2$ copies\\as checks};
 \draw[qft wire] (correct.east) -- (split);
 \draw[quantum] (split) |- (export.west);
 \draw[quantum] (split) |- (replace.west);
 \node[lab] (seeds) at (1.55,-1.60)
   {$m/2$ ideal checks\\[-1pt]{\footnotesize(first round only)}};
 \draw[quantum] (seeds.east) -| ([xshift=-0.65cm]checks.south);
 \coordinate (return) at (10.51,-1.60);
 \draw[quantum] (replace.south) -- (15.52,-1.60) -- (return);
 \node[flow label,above=2pt] at (return) {Next round};
 \draw[quantum] (return) -- (5.50,-1.60) --
   ([xshift=0.65cm]checks.south);
\end{tikzpicture}
\caption{Correcting and recycling a batch of Fourier Choi states
(Lemma~\ref{lem:preparation}). We measure only the $m/2$ checks
(Figure~\ref{fig:check-arithmetic}) and use a classical decoder to
determine which corrections to apply to the $m$ imperfect copies.
We use half of the corrected batch for the QFT and recycle the
other half as checks for the next round.
Solid and dashed arrows carry quantum states and classical
information, respectively.}
\label{fig:factory}
\end{figure}

\begin{figure}[!htbp]
\centering
\begin{tikzpicture}[x=1cm,y=1cm,
 every node/.style={font=\small},
 every path/.style={line cap=round},
 gate/.style={qft gate,minimum width=0.90cm},
 region/.style={qft interaction,line width=0.5pt},
 check/.style={text=black},
 state label/.style={inner sep=0pt,font=\footnotesize},
 panel description/.style={anchor=west,inner xsep=0pt,font=\small},
 meter/.style={gate,qft meter},
 stage/.style={qft stage}]
 \draw[qft frame] (0,-6.15) rectangle (17.20,1.85);
 \node[qft title]
   (figtitle) at (8.60,1.85) {Syndrome extraction};
 \draw[qft readout,line width=0.5pt] (10.65,-1.35) rectangle (16.85,0.25);
 \draw[region] (5.50,-6.00) rectangle (11.70,-2.30);
 \node[stage,anchor=west,text=black]
   (rowtitle) at (0.30,0.90) {(a) Row $j$ of $H$};
 \node[panel description] at (4.25,0.90) {Measuring entry $j$ of the phase syndrome};
 \node (sumdef) at (13.75,0.90)
   {$s_j^{(u)}\coloneqq\sum_{i=1}^m H_{j\je{,}i}u^{(i)}\bmod2^p$};
 \node[check,inner xsep=3pt,inner ysep=0pt] (initial) at (1.65,-0.55)
   {$\ket{F_p}=\ket{F_{0,0}}$};
 \node[check,inner xsep=3pt,inner ysep=0pt] (accumulated) at (8.85,-0.55)
   {$\ket{F_{s_j^{(u)},0}}$};
 \draw[qft wire,draw=qftPhase,-{Latex[length=1.5mm]}]
   (initial.east)--node[above,font=\footnotesize,text=black] (repeatlabel) {apply (b)}
   node[below,font=\footnotesize,text=black] (selectedlabel)
   {for each $i$ with $H_{j\je{,}i}=1$} (accumulated.west);

 \draw[decorate,decoration={brace,mirror,amplitude=3pt},line width=0.55pt]
   (9.80,-0.10)--(9.80,-1.00);
 \draw[qft wire] (10.00,-0.15)--(11.20,-0.15);
 \draw[qft wire] (10.00,-0.95)--(11.20,-0.95);
 \node[anchor=south,font=\footnotesize,inner sep=1pt]
   (rclabel) at (10.27,-0.10) {$R_c$};
 \node[anchor=south,font=\footnotesize,inner sep=1pt]
   (sclabel) at (10.27,-0.90) {$S_c$};
 \node[meter] (mz) at (11.20,-0.15) {\qftmeter{Z}};
 \node[meter] (mf) at (11.20,-0.95) {\qftmeter{F}};
 \node[gate,draw=qftReadout,minimum width=3.90cm,minimum height=1.10cm]
   (syndrome) at (14.67,-0.55) {$s_j^{(u)}=(t-r)\bmod 2^p$};
 \draw[qft classical] (mz.east)--(mz.east -| syndrome.west);
 \draw[qft classical] (mf.east)--(mf.east -| syndrome.west);
 \node[anchor=south,font=\footnotesize,inner sep=1pt]
   (routcome) at (12.18,-0.11) {$r$};
 \node[anchor=south,font=\footnotesize,inner sep=1pt]
   (toutcome) at (12.18,-0.91) {$t$};
 \node[stage,anchor=west,text=black]
   (interactiontitle) at (0.30,-1.95) {(b) One interaction};
 \node[panel description] at (4.25,-1.95) {Adding one phase label to the check};
 \foreach \name/\yy in {R_d/-2.70,S_d/-3.60,R_c/-4.75,S_c/-5.65}
   \node[anchor=east] at (3.55,\yy) {$\name$};
 \draw[decorate,decoration={brace,amplitude=4pt},line width=0.55pt]
   (2.85,-3.75)--(2.85,-2.55);
 \draw[decorate,decoration={brace,amplitude=4pt},line width=0.55pt]
   (2.85,-5.80)--(2.85,-4.60);
 \node[state label,anchor=east] at (2.60,-2.90) {Imperfect copy};
 \node[anchor=east,inner sep=0pt] (datain) at (2.60,-3.37)
   {$\ket{F_{u^{(i)},v^{(i)}}}$};
 \node[state label,anchor=east] at (2.60,-4.95) {Check};
 \node[check,anchor=east,inner sep=0pt] (checkin) at (2.60,-5.42)
   {$\ket{F_{a,0}}$};
 \foreach \yy in {-2.70,-3.60,-4.75,-5.65}
   \draw[qft wire] (3.70,\yy)--(13.50,\yy);
 \draw[qft wire] (6.95,-2.70)--(6.95,-4.75);
 \fill (6.95,-2.70) circle (1.4pt);
 \node[gate] at (6.95,-4.75) {$+R_d$};
 \draw[qft wire] (10.25,-3.60)--(10.25,-5.65);
 \fill (10.25,-5.65) circle (1.4pt);
 \node[gate] at (10.25,-3.60) {$-S_c$};
 \draw[decorate,decoration={brace,amplitude=4pt},line width=0.55pt]
   (13.70,-2.55)--(13.70,-3.75);
 \draw[decorate,decoration={brace,amplitude=4pt},line width=0.55pt]
   (13.70,-4.60)--(13.70,-5.80);
 \node[state label,anchor=west] at (14.05,-2.90) {Unchanged copy};
 \node[anchor=west,inner sep=0pt] (dataout) at (14.05,-3.37)
   {$\ket{F_{u^{(i)},v^{(i)}}}$};
 \node[state label,anchor=west] at (14.05,-4.95) {Updated check};
 \node[check,anchor=west,inner sep=0pt] (checkout) at (14.05,-5.42)
   {$\ket{F_{a+u^{(i)},0}}$};
\end{tikzpicture}
\caption{Extracting one syndrome entry with an ideal check
(Lemma~\ref{lem:syndrome-extraction}).
In (a) the first check of pair $j$ interacts with each copy
$i\in I_j$ via the circuit in (b), which implements Eq.~\eqref{eq:ulabel}.
Measuring $R_c$ and $S_c$ in the computational and Fourier bases
gives $r$ and $t$, respectively, with $s_j^{(u)}=(t-r)\bmod 2^p$.
We swap the two registers of each copy $i\in I_j$, repeat (a) with the second
check to obtain $s_j^{(v)}=(r-t)\bmod 2^p$ from the new outcomes,
and then swap back. Each register has $p$ qubits.}
\label{fig:check-arithmetic}
\end{figure}
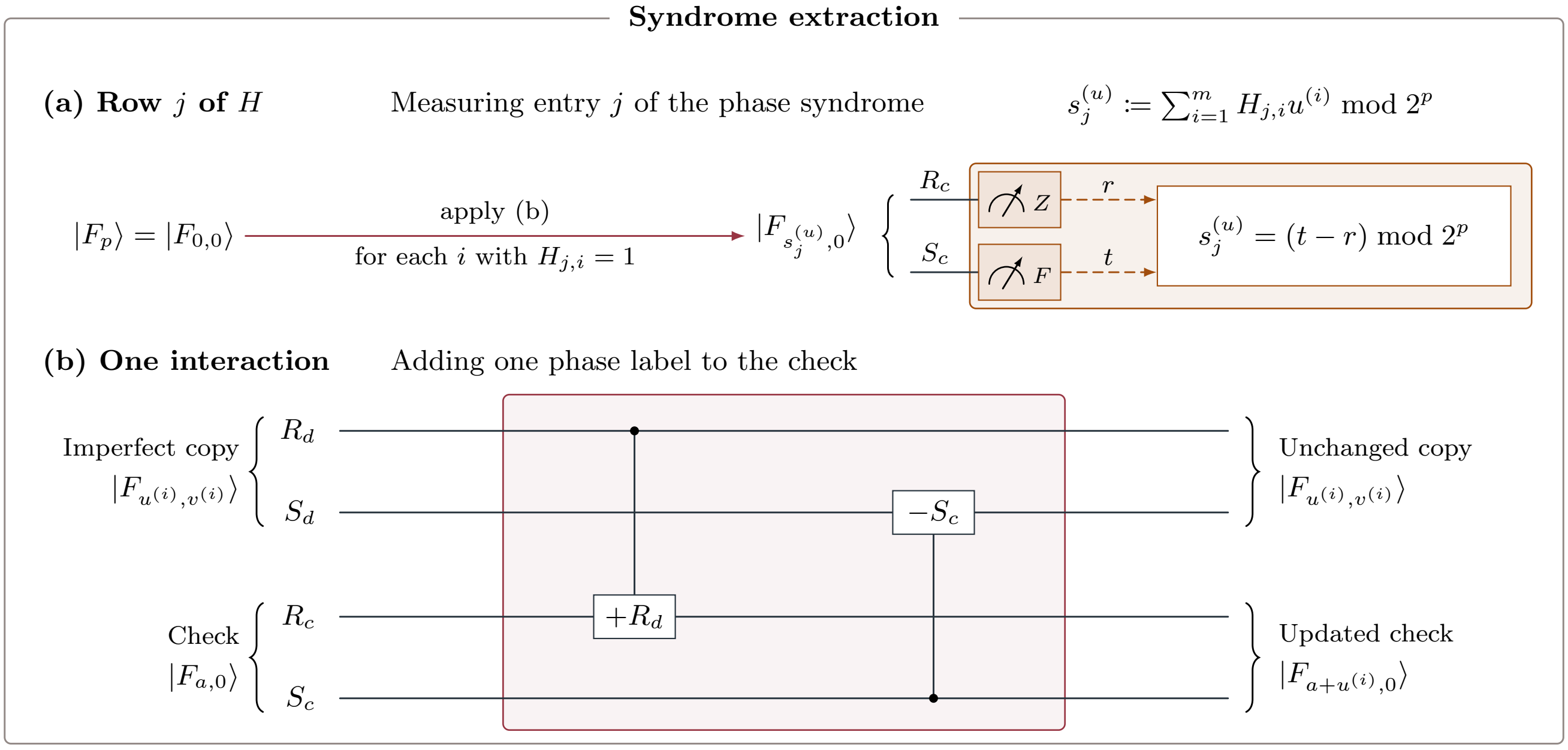

We now show how to correct $m$ copies of $\rho_{p,w}$ by measuring
only $m/2$ ideal checks (perfect copies of the Fourier Choi state
$\ket{F_p}$), as illustrated in Figure~\ref{fig:factory}.
We let two checks interact with the same subset of the $m$
imperfect copies and then measure one to obtain the sum of the phase
labels and the other to obtain the sum of the shift labels, both
modulo $2^p$ (Figure~\ref{fig:check-arithmetic}).

\par\medskip\noindent\textbf{Measuring the checks.}
For $m$ divisible by four, we choose in advance $m/4$ possibly
overlapping subsets $I_1,\ldots,I_{m/4}$ of the $m$ imperfect
copies, assign two ideal checks to each subset (one for the phase
labels and one for the shift labels), and record the subsets in
a binary \emph{check matrix} $H$ with $H_{j,i}=1$ if and only
if $i\in I_j$.

By Eq.~\eqref{eq:twirled}, we can treat copy $i$ as a state
$\ket{F_{u^{(i)},v^{(i)}}}$ with unknown phase label $u^{(i)}$
and shift label $v^{(i)}$. For the whole batch, we collect these
labels in the vectors $\mathbf u\coloneqq(u^{(1)},\ldots,u^{(m)})^\top$
and $\mathbf v\coloneqq(v^{(1)},\ldots,v^{(m)})^\top$.
In the next lemma, we show how to extract the phase and shift
syndromes by measuring only the checks (Figure~\ref{fig:check-arithmetic}).

\Needspace{12\baselineskip}
\begin{lemma}[Syndrome extraction]\label{lem:syndrome-extraction}
For each subset $I_j$, we use two ideal checks, each initially in
the state $\ket{F_p}$, to measure the sums of the phase and shift
labels, respectively (Figure~\ref{fig:check-arithmetic}),
\begin{equation}\label{eq:code-parameters}
 s_j^{(u)}\coloneqq\sum_{i\in I_j}u^{(i)}\bmod M,\qquad
 s_j^{(v)}\coloneqq\sum_{i\in I_j}v^{(i)}\bmod M,\qquad M=2^p.
\end{equation}
For fixed labels $\mathbf u$ and $\mathbf v$, we thus obtain the
two \emph{modular syndromes} $s^{(u)}=H\mathbf u\bmod M$ and
$s^{(v)}=H\mathbf v\bmod M$ without disturbing the batch,
\[
 \underbrace{\bigotimes_{i=1}^{m}\ket{F_{u^{(i)},v^{(i)}}}}_{\text{input batch}}
 \otimes
 \underbrace{\ket{F_p}^{\otimes m/2}}_{\text{ideal checks}}
 \quad\longmapsto\quad
 \underbrace{\bigotimes_{i=1}^{m}\ket{F_{u^{(i)},v^{(i)}}}}_{\text{unchanged batch}}
 \otimes
 \underbrace{\ket{s^{(u)},s^{(v)}}}_{\text{classical syndromes}}.
\]
\end{lemma}

\begin{proof}
Fix a subset $I_j$ and work modulo $M=2^p$. We first show how
the circuit in Figure~\ref{fig:check-arithmetic}(a) recovers the
sum of the phase labels without disturbing the copies.

\par\medskip\noindent\textbf{Accumulating the phase labels.}
Writing $\ket{\widetilde t}\coloneqq F_M\ket t$ for the Fourier-basis
state of index $t$, Eq.~\eqref{eq:resource-basis} gives
\begin{equation}\label{eq:check-expansion}
 \ket{F_{u,v}}
 =\frac1M\sum_{x,y=0}^{M-1}\omega^{(x+u)y-vx}\ket{x,y}
 =\frac1{\sqrt M}\sum_{x=0}^{M-1}\omega^{-vx}\ket x\ket{\widetilde{x+u}}.
\end{equation}
Thus the phase label $u$ is simply the difference between the Fourier-basis
index of the second register and the computational-basis index of the first.

The check starts in $\ket{F_p}=\ket{F_{0,0}}$. We show that each
interaction in Figure~\ref{fig:check-arithmetic}(b) adds the phase
label $u$ of an imperfect copy to the running sum $a$ stored in
the check,
\begin{equation}\label{eq:ulabel}
 \underbrace{\ket{F_{u,v}}}_{\text{imperfect copy}}
 \underbrace{\ket{F_{a,0}}}_{\text{check}}
 \longmapsto
 \underbrace{\ket{F_{u,v}}}_{\text{unchanged copy}}
 \underbrace{\ket{F_{a+u,0}}}_{\text{updated check}}.
\end{equation}
To see this, denote the registers of the copy by $R_d,S_d$ and
those of the check by $R_c,S_c$. For each term
$\ket x\ket{\widetilde{x+u}}$ in the expansion of the copy, the
two gates in Figure~\ref{fig:check-arithmetic}(b) act on the check as
\[
 \ket{F_{a,0}}
 \xrightarrow{\ +R_d\ }\ket{F_{a-x,0}}
 \xrightarrow{\ -S_c\ }\ket{F_{a+u,0}}.
\]
In the first step, we add $x$ to $R_c$, decreasing the difference
between the two indices of the check by $x$. In the second, we
subtract $S_c$ from $S_d$.
For each computational-basis value $s$ of $S_c$, we have
$T_{-s}\ket{\widetilde{x+u}}=\omega^{s(x+u)}\ket{\widetilde{x+u}}$,
so the resulting phase increases the Fourier-basis index of $S_c$
by $x+u$ while leaving $S_d$ unchanged.

The label of the check thus becomes $a-x+(x+u)=a+u$.
Since the resulting state of the check is independent of $x$, it
factors out of the superposition, leaving the imperfect copy
unchanged. This proves Eq.~\eqref{eq:ulabel}.

\par\medskip\noindent\textbf{Measuring the checks.}
After one interaction with each copy in $I_j$, the first check is in
$\ket{F_{s_j^{(u)},0}}$. By Eq.~\eqref{eq:check-expansion} with
$u=s_j^{(u)}$ and $v=0$, measuring $R_c$ in the computational basis
and $S_c$ in the Fourier basis gives outcomes $r$ and $t=r+s_j^{(u)}$,
respectively, so we recover $s_j^{(u)}=(t-r)\bmod M$.

To recover the sum of the shift labels, we swap the two registers
of each copy $i\in I_j$ and repeat the procedure with the second check. Since
$\Swap\ket{F_{u,v}}=\ket{F_{-v,-u}}$ by Eq.~\eqref{eq:resource-basis},
this check accumulates $-s_j^{(v)}$, so the new outcomes give
$s_j^{(v)}=(r-t)\bmod M$. We then swap back, restoring all copies
to their original states.
\end{proof}

\par\medskip\noindent\textbf{Classical decoding.}
Measuring the $m/2$ ideal checks gives us $m/4$ sums $s_j^{(u)}$
of the phase labels and $m/4$ sums $s_j^{(v)}$ of the shift labels
(Eq.~\eqref{eq:code-parameters}). In the next lemma, we show that
for suitably chosen subsets $I_j$, we can recover all $m$ phase
labels and all $m$ shift labels by purely classical postprocessing
of these sums, provided the transition bound in Lemma~\ref{lem:raw} holds.

\Needspace{6\baselineskip}
\begin{lemma}[Recovery from syndromes]\label{lem:decoding}
For suitably chosen subsets $I_j$, we can recover all $m$ phase
labels from the $m/4$ sums $s_j^{(u)}$ provided that at each bit
position at most $\tau m$ phase labels undergo a transition,
where $0<\tau<1$ is a constant. The same check matrix $H$ works
for the shift labels and for every $p\ge1$.

Each label appears in only a constant number of sums, and decoding
takes $O(mp\log(mp))$ bit operations on every input. We can
choose such subsets for an unbounded sequence of batch sizes
divisible by four, with successive sizes differing by at most a
constant factor.
\end{lemma}

We prove Lemma~\ref{lem:decoding} in Appendix~\ref{app:decoding}.
To see the idea, write the $m$ phase labels $u^{(1)},\ldots,u^{(m)}$
in binary, one $p$-bit label per row. We recover these labels one
column at a time, starting from the least significant bit.
Under the transition bound of Lemma~\ref{lem:raw}, each column
differs from the preceding one (initially all zeros) in only a small
fraction of its entries, so we need only identify which bits to flip.

Consider one of the measured sums $s_j^{(u)}$. Since we have already
recovered the lower bits of all the labels in $I_j$, we know the
carry and can predict the current bit of the sum assuming that none
of these labels undergoes a transition. A single transition flips
this bit, whereas two transitions cancel. Comparing the predicted
and measured bits thus tells us whether the number of transitions
in $I_j$ is odd or even.

From these $m/4$ parity checks, the binary decoder of Ref.~\cite{SS96}
identifies which bits of the preceding column we need to flip to
recover the current one. We thus apply the decoder $p$ times for
the phase labels and another $p$ times for the shift labels
$v^{(1)},\ldots,v^{(m)}$, without any further quantum measurements.

\Needspace{10\baselineskip}
\par\medskip\noindent\textbf{Correcting the copies.}
Once we have decoded both labels of each copy, we use them to
determine the phase rotations and shifts needed to restore
$\ket{F_p}$, as we show in the next lemma.

\begin{lemma}[Correction with ideal checks]\label{lem:ideal-correction}
Let $m,H,\tau$ be as in Lemma~\ref{lem:decoding} and let $p\ge1$.
Suppose that at each bit position at most $\tau m$ phase labels
and at most $\tau m$ shift labels undergo a transition. Then
the procedure in Figures~\ref{fig:factory} and~\ref{fig:check-arithmetic}
corrects all $m$ copies exactly,
\[
 \underbrace{\bigotimes_{i=1}^{m}\ket{F_{u^{(i)},v^{(i)}}}}_{\text{input batch}}
 \otimes
 \underbrace{\ket{F_p}^{\otimes m/2}}_{\text{ideal checks}}
 \quad\longmapsto\quad
 \underbrace{\ket{F_p}^{\otimes m}}_{\text{corrected batch}}.
\]
For all error labels and measurement outcomes, we retain all $m$
copies and use $O(mp)$ elementary quantum operations and
$O(mp\log(mp))$ classical bit operations for decoding.
\end{lemma}

\begin{proof}
Under the stated assumption, we recover both labels of each copy
$i$ without disturbing it (Lemmas~\ref{lem:syndrome-extraction}
and~\ref{lem:decoding}), so applying $Z_{-u^{(i)}}$ followed by
$T_{-v^{(i)}}$ to its second register restores $\ket{F_p}$
by Eq.~\eqref{eq:resource-basis}.
On every input, we decode both syndromes in $O(mp\log(mp))$ bit
operations (Lemma~\ref{lem:decoding}), apply the resulting corrections
and keep all $m$ copies, using only $O(p)$ quantum operations per
copy since each interacts with a constant number of checks.
\end{proof}

\subsection{Recycling the corrected copies}\label{sec:repeated-production}\label{sec:production-round}

So far we have assumed that each check starts in the ideal state
$\ket{F_p}$, but we need to prepare only the first $m/2$ checks
exactly since we set aside half of each corrected batch for the
QFT and recycle the other half as checks for the next round
(Figure~\ref{fig:factory}). In the next lemma, we show that even
if the recycled checks are imperfect and correlated with the
copies already set aside, each round increases the joint trace-norm
error by at most the error we would incur with ideal checks.

\Needspace{10\baselineskip}
\begin{lemma}[Error in one round]\label{lem:round}
Fix $p\ge1$ and let $m,H,\tau$ be as in Lemma~\ref{lem:decoding}.
For this threshold $\tau$, choose $w_0$ and $\kappa$ as in
Lemma~\ref{lem:raw}.
Let $\mathcal R$ be the channel in Figure~\ref{fig:factory} that
uses the $m/2$ checks in $S$ to correct an independently prepared
batch in the state $\rho_{p,w_0}^{\otimes m}$ and returns only
the $m$ corrected copies. Recall that $\phi_p=\rhok p$ is the
density matrix of the ideal Fourier Choi state.
For any reference system $A$, joint input state $\rho_{SA}$
and target state $\sigma_A$,
\begin{equation}\label{eq:round-error}
 \underbrace{\|(\mathcal R\otimes\mathrm{id}_A)(\rho_{SA})
       -\phi_p^{\otimes m}\otimes\sigma_A\|_1}_{\text{joint error after the round}}
 \le \underbrace{\|\rho_{SA}-\phi_p^{\otimes m/2}\otimes\sigma_A\|_1}_{\text{joint error before the round}}
      +4p e^{-\kappa m}.
\end{equation}
\end{lemma}

\begin{proof}
To separate the error already present from the error introduced
in this round, we add and subtract
$\mathcal R(\phi_p^{\otimes m/2})\otimes\sigma_A$, the output
for ideal checks and reference state $\sigma_A$. This gives
\begin{equation}\label{eq:batch-error}
\begin{aligned}
 &\|(\mathcal R\otimes\mathrm{id}_A)(\rho_{SA})
        -\phi_p^{\otimes m}\otimes\sigma_A\|_1\\
 &\quad\le \|(\mathcal R\otimes\mathrm{id}_A)(\rho_{SA})
        -\mathcal R(\phi_p^{\otimes m/2})\otimes\sigma_A\|_1
        +\|\mathcal R(\phi_p^{\otimes m/2})-\phi_p^{\otimes m}\|_1\\
 &\quad\le \|\rho_{SA}-\phi_p^{\otimes m/2}\otimes\sigma_A\|_1
        +\|\mathcal R(\phi_p^{\otimes m/2})-\phi_p^{\otimes m}\|_1\\
 &\quad\le \|\rho_{SA}-\phi_p^{\otimes m/2}\otimes\sigma_A\|_1
        +4p e^{-\kappa m}.
\end{aligned}
\end{equation}
The first inequality follows from the triangle inequality and
the fact that tensoring with $\sigma_A$ leaves the trace norm
unchanged. In the second, contractivity of the trace norm under
$\mathcal R\otimes\mathrm{id}_A$ bounds the first term by the
joint error before the round. Indeed, the decoder
returns estimates for every measurement outcome
(Appendix~\ref{app:decoding}) and we keep all $m$ copies, so
$\mathcal R$ is trace preserving.

For the last inequality, recall that with ideal checks the
trace-norm error is zero whenever the condition of
Lemma~\ref{lem:ideal-correction} holds and at most two otherwise.
By our choice of $w_0$, this condition fails with probability at
most $2p e^{-\kappa m}$ (Lemma~\ref{lem:raw}). By convexity of
the trace norm, averaging over the labels thus gives an error of
at most $4p e^{-\kappa m}$.
\end{proof}

\subsection{Proof of Lemma~\ref{lem:preparation}}\label{sec:proof-preparation}

\begin{proof}
Since we set aside $m/2$ copies per round for the QFT,
$B\coloneqq\lceil 2Q/m\rceil$ rounds suffice.

\par\medskip\noindent\textbf{Joint error.}
For the analysis, we postpone the QFT until all $Q$ copies are
ready. After $j$ rounds, we have set aside $jm/2$ copies for the
QFT and kept $m/2$ as checks. Since the two groups may be
correlated, we track their joint state $\rho^{(j)}$. We have
\begin{equation}\label{eq:factory-error-sum}
\begin{aligned}
 \|\rho_Q-\phi_p^{\otimes Q}\|_1
 &\le \|\rho^{(B)}-\phi_p^{\otimes (B+1)m/2}\|_1\\
 &\le \|\rho^{(B-1)}-\phi_p^{\otimes Bm/2}\|_1+4p e^{-\kappa m}\\
 &\le \|\rho^{(0)}-\phi_p^{\otimes m/2}\|_1+B\cdot 4p e^{-\kappa m}\\
 &=4Bp e^{-\kappa m}\le 4Qp e^{-\kappa m}.
\end{aligned}
\end{equation}
The first inequality follows because discarding the final checks
and any unused copies cannot increase the trace-norm distance.
In the second line, we apply Lemma~\ref{lem:round} to the last
round, and in the third we repeat the argument for the preceding
$B-1$ rounds. In each application, we take the copies already set
aside for the QFT as the reference system $A$ and their ideal
product state as $\sigma_A$. The last line follows since we
prepare the initial checks exactly and $B\le Q$.

\par\medskip\noindent\textbf{Choosing the batch size.}
To achieve an error of at most $\eps/4$, it thus suffices to
choose the smallest batch size allowed by Lemma~\ref{lem:decoding}
satisfying
\begin{equation}\label{eq:batch-size}
 m\ge\frac1\kappa\ln\frac{16Qp}{\eps}.
\end{equation}
Since $Qp=\Theta(n)$ and consecutive allowed batch sizes differ
by at most a constant factor, we obtain $m=\Theta(\log(n/\eps))$.

\par\medskip\noindent\textbf{Preparation cost.}
Preparing the initial checks exactly costs $O(mp^2)$ gates,
while preparing and correcting each batch takes $O(mp)$ quantum
operations (Lemmas~\ref{lem:raw} and~\ref{lem:ideal-correction}).
Since $Bm\le 2Q+m$, the total cost is
\begin{equation}\label{eq:factory-cost-sum}
 G_{\rm prep}=O(mp^2+Bmp)=O(Qp+mp^2)=O(n+b^2\log(n/\eps)).
\end{equation}

\par\medskip\noindent\textbf{Auxiliary qubits.}
We can consume the copies set aside for the QFT as soon as they
are available, since the corresponding operations commute with
subsequent preparation rounds even when the copies and checks
are correlated. By reusing the registers of the measured checks
and consumed copies, we need to store only one batch and its
checks at a time, requiring $O(mp)=O(b\log(n/\eps))$ auxiliary
qubits.
\end{proof}

In practice, we can alternate between two preparation circuits,
each initialized with its own $m/2$ ideal checks. While the QFT uses
half of batch~1, the second circuit prepares and corrects batch~2.
The circuits then exchange roles. While the QFT uses half of
batch~2, the first circuit prepares batch~3 and corrects it using
the other half of batch~1 as checks. This doubles the workspace
for state preparation and leaves the asymptotic gate count unchanged.

\section{Proof of the main results}\label{sec:mainproofs}

\begin{proof}[Proof of the upper bounds in Theorem~\ref{thm:main}]
For any $0<\eps<1$, we show that imperfect state preparation and
truncation of the QFT each contribute at most $\eps/4$ to the
diamond-norm error. This leaves $\eps/2$ for the Clifford+$T$
compilation discussed below.

\par\medskip\noindent\textbf{Approximation error.}
We choose the block size $b$ as in Lemma~\ref{lem:implementation}
with $\eps_{\rm outer}=\eps/8$. Explicitly, we take
\begin{equation}\label{eq:main-parameters}
 \ell\coloneqq\left\lceil\log_2\frac{16\pi n}{\eps}\right\rceil,\qquad
 b\coloneqq\min\{n,\ell\},\qquad p\coloneqq2b,\qquad
 L\coloneqq\lceil n/b\rceil,\qquad Q\coloneqq2L-1.
\end{equation}
As in Section~\ref{sec:proof-preparation}, we analyze the circuit
as if we had prepared all $Q$ Fourier Choi states in advance.
With the ideal state $\phi_p^{\otimes Q}$, the circuit implements
$\Ucal_{n,b}(\rho)\coloneqq U_{n,b}\rho U_{n,b}^\dagger$.
With the joint state $\rho_Q$ of Lemma~\ref{lem:preparation},
the same circuit implements $\widetilde{\Fcal}_n$. Letting
$\sigma$ range over all joint states of the input and a reference
system, we have
\begin{equation}\label{eq:unitary-channel-bound}
\begin{aligned}
 \|\widetilde{\Fcal}_n-\Fcal_n\|_\diamond
 &\le \underbrace{\|\widetilde{\Fcal}_n-\Ucal_{n,b}\|_\diamond}_{\text{preparation error}}
     +\underbrace{\|\Ucal_{n,b}-\Fcal_n\|_\diamond}_{\text{truncation error}}\\
 &\le \sup_\sigma\|\sigma\otimes\rho_Q-\sigma\otimes\phi_p^{\otimes Q}\|_1
     +2\|U_{n,b}-F_{2^n}\|_{\rm op}\\
 &=\|\rho_Q-\phi_p^{\otimes Q}\|_1
     +2\|U_{n,b}-F_{2^n}\|_{\rm op}\\
 &\le \eps/4+2\cdot(\eps/8)=\eps/2.
\end{aligned}
\end{equation}
In the first line, we use the triangle inequality. In the second,
we bound the preparation error by observing that, for every
$\sigma$, the trace-norm distance between the two inputs cannot
increase under the circuit. For the truncation error, we use
that the diamond-norm distance between two unitary channels is
at most twice the operator-norm distance between the
unitaries~\cite{Wat18}.

In the third line, tensoring with $\sigma$ leaves the trace norm
unchanged since $\|\sigma\|_1=1$. Thus the \emph{joint} preparation
error enters only once. In the last line, we bound this error by
$\eps/4$ using Lemma~\ref{lem:preparation} and the operator-norm
error by $\eps/8$ using Lemma~\ref{lem:implementation}.

\par\medskip\noindent\textbf{Quantum cost and auxiliary qubits.}
We supply the copies to the QFT as they become available. The
number $G$ of elementary quantum operations and the number $a$
of auxiliary qubits satisfy
\[
\begin{aligned}
 G&=O(n+b^2\ell)+O(n)=O(n+\ell^3),\\
 a&=O(b\ell)+O(b)=O(\ell^2).
\end{aligned}
\]
In both lines, the first term accounts for preparing the copies
(Lemma~\ref{lem:preparation}) and the second for implementing
$U_{n,b}$ with these copies (Lemma~\ref{lem:implementation}).
We used $b\le\ell=\Theta(\log(n/\eps))$.

\par\medskip\noindent\textbf{Classical cost.}
Recall that we prepare the copies in $B=\lceil 2Q/m\rceil$ rounds.
The total number $T_{\rm cl}$ of classical bit operations,
including preprocessing and feedforward, satisfies
\[
\begin{aligned}
 T_{\rm cl}
 &=\underbrace{O(m\operatorname{polylog}m)}_{\text{choosing the subsets}}
  +\underbrace{O(Bmp\log(mp))}_{\text{random bits and decoding}}
  +\underbrace{O(G\ell)}_{\text{generating the instructions}}\\
 &=O(\ell^2)+O((n+\ell^2)\log\ell)+O((n+\ell^3)\ell)\\
 &=O(n\log(n/\eps)+\log^4(n/\eps)).
\end{aligned}
\]
In the first line, we count the cost of listing the subsets
$I_j$ only once, since we reuse them in all $B$ rounds
(Appendix~\ref{app:decoding}). The second term accounts for
drawing $2mp$ random bits per round for twirling, computing the
$m/2$ syndrome entries by subtracting the check outcomes modulo
$2^p$ (Figure~\ref{fig:check-arithmetic}) and decoding both
syndromes (Lemma~\ref{lem:ideal-correction}).

For the third term, we generate one instruction per elementary
quantum operation. Each qubit address takes $O(\log(n+a))=O(\ell)$
bits, and we specify each rotation angle as $2\pi z/2^h$ with
$0\le z<2^h$ and $h\le p+1$. For example, after decoding a phase
label $\widehat u$, we apply $Z_{-\widehat u}$ by taking $h=p-j$
and $z=(-\widehat u)\bmod 2^h$ on qubit $j$ of the second register
(Section~\ref{sec:prelim}). To generate only the retained gates
in Figure~\ref{fig:raw-preparation}, we list the pairs $(i,r-i)$
with $0\le i\le r$ for each $\max\{0,p-w_0\}\le r<p$.
Thus each instruction requires only a constant number of shifts,
additions and truncations of $O(\ell)$-bit integers.

In the second line, we use the bound on $G$ above and
$Bmp\le(2Q+m)p=O(n+\ell^2)$, since $Qp=\Theta(n)$,
$m=\Theta(\ell)$ and $p\le 2\ell$. The last line follows since
generating the instructions gives the dominant term and
$\ell=\Theta(\log(n/\eps))$.

Listing the subsets requires at most $O(\ell^2)$ bits of
workspace. We then generate the instructions as needed and reuse
the same $O(mp+m\log m)=O(\ell^2)$ classical bits in
each round (Appendix~\ref{app:decoding}).

\par\medskip\noindent For any fixed inverse-polynomial $\eps$,
the parameters $m$, $p$ and $\ell$ are all of order $\log n$,
so $Bmp=O(n)$. We thus use
$O(n)$ elementary quantum operations, $O(\log^2 n)$ auxiliary
qubits and $O(n\log n)$ classical bit operations.
\end{proof}

The dominant $O(n\log n)$ term in the classical runtime bound
above comes from writing out $O(n)$ circuit instructions of
$O(\log n)$ bits each (decoding all batches takes only
$O(n\log\log n)$ bit operations by Appendix~\ref{app:decoding}).
In the word-RAM model~\cite[Sec.~1.4]{Morin13} with $\Theta(\log n)$-bit
words, we generate each instruction in constant time and decode
each $m$-bit column in $O(m)$ word operations ($O(Bmp)=O(n)$
over all $B$ batches), so the entire algorithm runs in linear
time if each elementary quantum operation also takes constant time.

Finally, the constant-overhead compilation theorem of Zhang et
al.~\cite[Theorem~1 and Remark~5]{ZTKGG26} also applies when
the gates to be compiled depend on previous measurement outcomes.
For any fixed inverse-polynomial $\eps$, we can thus compile our
adaptive circuit into $O(n)$ Clifford+$T$ gates with an additional
diamond-norm error of at most $\eps/2$, so the total error is at
most $\eps$.

\section{Discussion}\label{sec:discussion}

We have shown that, with measurements and classical feedforward,
the gate complexity of approximating the $n$-qubit QFT to any fixed
inverse-polynomial accuracy in diamond norm is $\Theta(n)$.
Although we see potential for a practical implementation, we view
this result as primarily of fundamental interest since we save
only a logarithmic factor over the already efficient
$O(n\log n)$ circuit~\cite{Cop94,CW00}.

More generally, for a target error $\eps$, our adaptive circuit uses
$O(n+\log^3(n/\eps))$ elementary quantum operations (Section~\ref{sec:mainproofs}),
so the circuit has linear size even for $\eps=2^{-n^{1/3}}$.

How do the optimal gate count and classical runtime depend on $n$
and $\eps$? Can we attain both optima without
intermediate measurements, and if so, how few auxiliary qubits do we need?

In our companion paper~\cite{MEB26Unitary}, we show that
$\Theta(n+\log(1/\eps))$ gates are necessary and sufficient to
approximate the $n$-qubit QFT to diamond-norm error at most $\eps$
with a unitary circuit over $\{H,T,\CNOT\}$, so the gate count
remains linear in $n$ even for $\eps=2^{-n}$.
We also show that the optimal expected $T$-count for Clifford+$T$
circuits is $\Theta(n+\log(1/\eps))$ even if we allow intermediate
Pauli measurements and classical feedforward~\cite{MEB26Unitary}.

The constants are so large, however, that we consider the unitary algorithm
\emph{galactic} in its current form.
The adaptive circuit presented here appears simpler to implement
and achieves the optimal gate count at the inverse-polynomial
accuracy typically required in applications. We also found it
particularly appealing that approximating the $n$-qubit QFT reduces
to injecting copies of the same $O(\log n)$-qubit Fourier Choi state,
which we prepare efficiently through joint error correction,
and we wanted to present this idea here.

\section*{AI disclosure}
\noindent\textbf{How we got the result.}\enspace
On October~6, 2026, following OpenAI's announcement of a faster
algorithm for the exact discrete Fourier transform~\cite{OAI26DFT},
we asked GPT-6 Astra to find the optimal gate
complexity of the QFT. It proposed an improved exact QFT circuit
(later reported in Ref.~\cite{KMPS26} and omitted here) but found
no further improvement for unitary circuits despite repeated prompting.
When we asked on October~10 whether intermediate measurements and
classical feedforward could help, the model found an initial version
of our adaptive algorithm matching the linear lower bound for
approximating the QFT. We then carefully worked through the proof, simplified parts of the construction and curated its presentation.

\smallskip\noindent\textbf{Human understanding assessment.}\enspace
The corresponding authors certify that they understand the
results and proofs presented in this paper and can explain them
in their own words.

\smallskip\noindent\textbf{Lean verification.}\enspace
We asked GPT-6.3 Astra to formalize Theorem~\ref{thm:main}
in Lean~4 (\href{https://github.com/AntMele/linear-qft/tree/main/adaptive}{code on GitHub}).

\smallskip\noindent\textbf{Companion manuscript.}\enspace
After OpenAI released GPT-6.3 Astra on December~11, 2026,
we gave the model a draft of this paper and asked whether a linear-size
unitary circuit could approximate the QFT with exponentially small error.
We also asked it to determine the optimal gate complexity as a function
of the number of qubits $n$ and the target error $\eps$.
GPT-6.3 Astra found such a circuit and established the optimal gate count.
At our request, it wrote the companion manuscript~\cite{MEB26Unitary},
now on \href{https://hexagonmath.org/2612.05861v1}{Hexagon}
(also available in our \href{https://github.com/AntMele/linear-qft/tree/main/measurement-free}{GitHub repository}).

\section*{Acknowledgments}
We thank Robin Kothari, Daniel Miller, Raul Jayant Rao, and
Rolando Somma for stimulating discussions. We acknowledge support from BMFTR through
PhoQuant, QPIC, Hybrid++, QR.N, PASQUOPS, and QSolid, BMWK through
EniQmA, DFG through CRC~183 and SPP~2514, the EU Quantum Flagship
through PasQuans2 and Millenion, the Munich Quantum Valley, Berlin
Quantum, and the European Research Council through the Advanced
Grant DebuQC. A.A.M. also acknowledges a 2025 Google PhD Fellowship
and Anthropic's AI for Science program.

\Needspace{6\baselineskip}

\Needspace{10\baselineskip}
\appendix

\section{Block decomposition and implementation of the approximate QFT}\label{app:subroutines}

\begin{proof}[Proof of Lemma~\ref{lem:implementation}]
\setlength{\abovedisplayskip}{6pt plus 2pt minus 2pt}
\setlength{\belowdisplayskip}{6pt plus 2pt minus 2pt}
We first derive the exact block decomposition in
Figure~\ref{fig:implementation}(a) and bound the error from
keeping only the couplings between neighboring blocks. We then
show that the circuits in Figure~\ref{fig:coupling} implement
the phase couplings and block QFTs exactly.

\par\medskip\noindent\textbf{Exact block decomposition (Figure~\ref{fig:implementation}(a)).}
To prove Eq.~\eqref{eq:full-block-circuit-product}, it suffices to
show how to split off the first block. Let $A$ hold the $a$ most
significant input qubits and $B$ the remaining $q$ qubits. We claim
that
\begin{equation}\label{eq:blockfactor}
 F_{2^{a+q}}=\Pi_{a,q}(I\otimes F_{2^q})D_{a,q}(F_{2^a}\otimes I),
\end{equation}
where $D_{a,q}$ multiplies $\ket x_A\ket v_B$ by
$e^{2\pi ixv/2^{a+q}}$ and $\Pi_{a,q}$ exchanges the two registers.

Consider the input $\ket u_A\ket v_B$ and the output
$\ket k_B\ket x_A$, which encode the integers $2^qu+v$ and
$2^ak+x$, respectively. The corresponding matrix element is
\[
\begin{aligned}
 \bra{2^ak+x}F_{2^{a+q}}\ket{2^qu+v}
 &=\frac{1}{\sqrt{2^{a+q}}}
   \exp\!\left(2\pi i\frac{(2^qu+v)(2^ak+x)}{2^{a+q}}\right)\\
 &=\frac{1}{\sqrt{2^{a+q}}}
   \exp\!\left[2\pi i\left(\frac{ux}{2^a}
                     +\frac{xv}{2^{a+q}}+\frac{vk}{2^q}\right)\right]\\
 &=\underbrace{\bra x F_{2^a}\ket u}_{\text{QFT on }A}\,
   \underbrace{e^{2\pi ixv/2^{a+q}}}_{\text{phase coupling}}\,
   \underbrace{\bra k F_{2^q}\ket v}_{\text{QFT on }B}.
\end{aligned}
\]
In the first line, we use the definition of the QFT. In the
second, we expand the product and use $e^{2\pi iuk}=1$. The
middle factor in the last line depends on the output $x$ of the
first QFT and the input $v$ of the second, so we obtain it by
applying $D_{a,q}$ between the two QFTs. Finally, $\Pi_{a,q}$
puts the output in the order $\ket k_B\ket x_A$, proving
Eq.~\eqref{eq:blockfactor}.

We now apply Eq.~\eqref{eq:blockfactor} recursively to the QFT
on the remaining blocks. At step $i<L$, we take $A=A_i$ and
$B=A_{i+1}\cdots A_L$, obtaining $\widehat F_i$ followed by the
coupling $\widehat D_i$ in Eq.~\eqref{eq:full-phase-coupling}.
The recursion ends with $\widehat F_L$. Each exchange moves $A_i$
behind all subsequent blocks, so together the exchanges implement
the block reversal $\Pi$.
This proves Eq.~\eqref{eq:full-block-circuit-product}.

\par\medskip\noindent\textbf{Approximation error (Figure~\ref{fig:implementation}(b)).}
With one or two blocks the circuit is exact. For $L\ge3$, only
the first $L-2$ couplings change, since $\widehat C_{L-1}=\widehat D_{L-1}$.
We replace them one at a time. Let $V$ be the exact QFT circuit
with only $\widehat D_1$ replaced by $\widehat C_1$. Then
\begin{equation}\label{eq:block-op}
\begin{aligned}
 \|U_{n,b}-F_{2^n}\|_{\rm op}
 &\le \|U_{n,b}-V\|_{\rm op}+\|V-F_{2^n}\|_{\rm op}\\
 &=\|U_{n,b}-V\|_{\rm op}+\|\widehat C_1-\widehat D_1\|_{\rm op}\\
 &\le \sum_{i=1}^{L-2}\|\widehat C_i-\widehat D_i\|_{\rm op}\\
 &\le 2\pi(L-2)\,2^{-b}.
\end{aligned}
\end{equation}
In the first line, we apply the triangle inequality. In the
second, we use that $V$ and $F_{2^n}$ differ only in the first
coupling and that the operator norm is invariant under left and
right multiplication by unitaries. In the third, we repeat the
argument for the remaining $L-3$ couplings.

To prove the last inequality, fix $1\le i\le L-2$. Let $x$ be the
value of the transformed block $A_i$ and $v$ the value of the
remaining $q_i=n-ib$ qubits. Write $v=2^{q_i-b}y+z$, where $y$
encodes the $b$ bits of $A_{i+1}$ and $z$ the remaining $q_i-b$
bits. We have
\begin{equation}\label{eq:one-block-omission}
\begin{aligned}
 \|\widehat C_i-\widehat D_i\|_{\rm op}
 &=\max_{x,y,z}\left|e^{2\pi ixy/2^{a_i+b}}
                    -e^{2\pi ixv/2^{a_i+q_i}}\right|\\
 &=\max_{x,z}\left|1-e^{2\pi ixz/2^{a_i+q_i}}\right|\\
 &\le 2\pi\max_{x,z}\frac{x}{2^{a_i}}\frac{z}{2^{q_i}}\\
 &\le 2\pi\,2^{-b}.
\end{aligned}
\end{equation}
In the first line, we take the largest absolute difference between
corresponding diagonal entries of the two couplings
(Eqs.~\eqref{eq:full-phase-coupling} and~\eqref{eq:adjacent-phase-coupling}),
where $\widehat C_i$ acts as the identity on the blocks holding $z$.
In the second, we write
$v/2^{q_i}=y/2^b+z/2^{q_i}$ and factor out the common phase
due to $y$. In the third, we use $|1-e^{i\theta}|\le|\theta|$.
The last line follows from $x<2^{a_i}$ and $z<2^{q_i-b}$.

Summing over the $L-2$ modified couplings proves
Eq.~\eqref{eq:block-approximation}. The stated choice of $b$
gives zero error if $b=n$ and at most $2\pi n2^{-b}\le\eps_{\rm outer}$
otherwise.

\par\medskip\noindent\textbf{Phase coupling (Figure~\ref{fig:coupling}(a)).}
We first show how to apply the phase $e^{2\pi ixy/2^d}$ to
$\ket{x,y}_{X,Y}$, since both circuits in Figure~\ref{fig:coupling}
use this operation. For $\widehat C_i$, we take $X=B_i$ (the
output register of the QFT on $A_i$), $Y=A_{i+1}$ and
$d=a_i+a_{i+1}$.

Let $R,S$ hold one copy of $\ket{F_{2b}}$ and set
$M\coloneqq2^{2b}$, $\omega\coloneqq e^{2\pi i/M}$ and
$f\coloneqq 2^{2b-d}$, so that $\omega^{fxy}=e^{2\pi ixy/2^d}$.
For two full blocks $f=1$, while for a shorter last block
$f=2^{b-a_L}$. We obtain $fx$ by appending $2b-d$ zeros to
the binary expansion of $x$.

We add $fx$ to $R$ and $y$ to $S$ modulo $M$ and measure both
registers in the computational basis. For outcomes $r,s$, we apply
$C_s^{(d)}$ to $X$ and $C_r^{(2b)}$ to $Y$, where the local
correction on a $q$-qubit register is
\begin{equation}\label{eq:local-phase-correction}
 C_z^{(h)}\coloneqq\bigotimes_{j=0}^{q-1}P_{2\pi z2^j/2^h},
 \qquad C_z^{(h)}\ket x=e^{2\pi izx/2^h}\ket x.
\end{equation}
For input $\ket{x,y}$ and outcomes $r,s$, the unnormalized
output on $X,Y$ is
\[
\begin{aligned}
 \ket{\psi_{r,s}}
 &=\frac{\omega^{(r-fx)(s-y)}}{M}
    \bigl(C_s^{(d)}\otimes C_r^{(2b)}\bigr)\ket{x,y}\\
 &=\frac{1}{M}\,\omega^{rs-fsx-ry+fxy}\,\omega^{fsx+ry}\ket{x,y}\\
 &=\frac{\omega^{rs}}{M}\,\omega^{fxy}\ket{x,y}\\
 &=\frac{\omega^{rs}}{M}\,e^{2\pi ixy/2^d}\ket{x,y}.
\end{aligned}
\]
In the first line, we use that only the term with indices
$(r-fx,s-y)$ modulo $M$ in Eq.~\eqref{eq:Omega-intro} gives the
outcomes $r,s$ after the additions. In the second, we expand
$(r-fx)(s-y)$ and write out the phases of the two corrections
using Eq.~\eqref{eq:local-phase-correction}. These phases cancel
the terms $-fsx$ and $-ry$, giving the third line. The last line
follows from $f/M=2^{-d}$. Thus for $d=a_i+a_{i+1}$, every
outcome $(r,s)$ has probability $1/M^2$ and gives $\widehat C_i$
up to a global phase.

\par\medskip\noindent\textbf{Block QFT (Figure~\ref{fig:coupling}(b)).}
To implement $\widehat F_i=F_N$ with $N\coloneqq2^{a_i}$, we
initialize $B_i$ in $\ket+^{\otimes a_i}$ and use the same coupling
with $X=A_i$, $Y=B_i$ and $d=a_i$. For input $\ket x$ and outcomes
$r,s$, the unnormalized state after the coupling is
\[
 \frac{\omega^{rs}}{M}\ket x_{A_i}\otimes
 \frac1{\sqrt N}\sum_{y=0}^{N-1}e^{2\pi ixy/N}\ket y_{B_i}
 =\frac{\omega^{rs}}{M}\ket x_{A_i}\otimes F_N\ket x_{B_i}.
\]
To erase $x$ from $A_i$ without learning it, we measure $A_i$ in
the Fourier basis and subtract the outcome $t_i$ from $B_i$
modulo $N$. The unnormalized output on $B_i$ is
\[
\begin{aligned}
 \ket{\psi_{r,s,t_i}}
 &=\frac{\omega^{rs}}{M}\bigl(\bra{t_i}F_N^\dagger\ket x\bigr)
    T_{-t_i}F_N\ket x\\
 &=\frac{\omega^{rs}}{MN}\sum_{y=0}^{N-1}
    e^{2\pi ix(y-t_i)/N}\ket{(y-t_i)\bmod N}\\
 &=\frac{\omega^{rs}}{MN}\sum_{z=0}^{N-1}e^{2\pi ixz/N}\ket z\\
 &=\frac{\omega^{rs}}{M\sqrt N}\,F_N\ket x.
\end{aligned}
\]
In the first line, we apply the measurement bra $\bra{t_i}F_N^\dagger$
on $A_i$ (Section~\ref{sec:prelim}) and the shift $T_{-t_i}$ on
$B_i$. In the second, we expand $F_N\ket x$ and use
$\bra{t_i}F_N^\dagger\ket x=e^{-2\pi ixt_i/N}/\sqrt N$.
In the third, we set $z=(y-t_i)\bmod N$, which runs over all
$N$ values independently of $t_i$. The last line follows from
the definition of $F_N$. Thus each outcome $(r,s,t_i)$ has probability $1/(M^2N)$
and leaves $B_i$ in $F_N\ket x$ up to a global phase.

In both calculations, the prefactor is independent of the input.
By linearity, the circuits therefore implement $\widehat C_i$
and $\widehat F_i$ on arbitrary superpositions, including inputs
entangled with a reference register.

\par\medskip\noindent\textbf{Quantum cost and auxiliary qubits.}
Whatever the measurement outcomes, each of the $Q=2\lceil n/b\rceil-1$
block QFTs and phase couplings uses one ideal copy of $\ket{F_{2b}}$
and $O(b)$ operations (Figure~\ref{fig:coupling} and Section~\ref{sec:prelim}),
giving $O(bQ+n)=O(n)$ elementary quantum operations in total,
including the final swaps.
We need only $O(b)$ extra qubits for $B_1$ and modular arithmetic,
since $a_{i+1}\le a_i$ allows us to reuse the qubits of $A_i$
for $B_{i+1}$ after measurement and reset.
\end{proof}

\Needspace{12\baselineskip}
\section{Imperfect states and transition bounds}\label{app:raw}

We prove Lemma~\ref{lem:raw} by showing that, for either error
label, the probability of a transition at any given bit position
is at most $12\pi^2\,4^{-w}$. Since this bound is independent
of $p$, we can choose the truncation width $w$ to depend only
on the decoding threshold $\tau$ of Lemma~\ref{lem:decoding}.

\par\medskip\noindent\textbf{From the omitted rotations to the error labels.}
Let $M\coloneqq 2^p$ and $\omega\coloneqq e^{2\pi i/M}$. Before
twirling, the truncated circuit in Figure~\ref{fig:raw-preparation}
prepares the state in Eq.~\eqref{eq:imperfect-state}, which we write as
\[
 \ket{\widetilde F_{p,w}}
 =\frac1M\sum_{x,y=0}^{M-1}\omega^{xy}g(x,y)\ket{x,y},
 \qquad g(x,y)\coloneqq e^{-i\Delta(x,y)}.
\]
Here $\omega^{xy}$ is the phase of $\ket{x,y}$ in the ideal
state $\ket{F_p}$. Writing $x_i,y_j$ for the bits of $x,y$,
we denote the total angle of the omitted rotations by
\begin{equation}\label{eq:omitted-phase}
 \Delta(x,y)\coloneqq 2\pi\sum_{\substack{0\le i,j<p\\i+j<p-w}}
 x_i y_j 2^{i+j-p}.
\end{equation}

The states $\ket{F_{u,v}}$ in Eq.~\eqref{eq:resource-basis}
form an orthonormal basis. Indeed, the diagonal unitary
$\ket{x,y}\mapsto\omega^{-xy}\ket{x,y}$ maps them to the product
Fourier basis $F_M\ket{-v\bmod M}\otimes F_M\ket u$.
The coefficient of $\ket{F_{u,v}}$ in
Eq.~\eqref{eq:raw-expansion} is
\begin{equation}\label{eq:raw-fourier-coefficients}
\begin{aligned}
 c_{u,v}
 &=\langle F_{u,v}\vert\widetilde F_{p,w}\rangle\\
 &=\frac1{M^2}\sum_{x,y=0}^{M-1}\omega^{-xy+vx-uy}\,\omega^{xy}g(x,y)\\
 &=\frac1{M^2}\sum_{x,y=0}^{M-1}g(x,y)\omega^{vx-uy}.
\end{aligned}
\end{equation}
In the second line, we write both states in the computational
basis. In the last line, the common phase $\omega^{xy}$ cancels,
so $c_{u,v}$ is a Fourier coefficient of $g$. After twirling,
the state $\ket{F_{u,v}}$ occurs in the mixture $\rho_{p,w}$
with probability $P(u,v)=|c_{u,v}|^2$ (Eq.~\eqref{eq:twirled}).

\par\medskip\noindent\textbf{Counting transitions.}
For either label $z=u$ or $z=v$, write
$z=\sum_{k=0}^{p-1}2^k z_k$, with $z_0$ the least significant bit.
As in Appendix~\ref{app:decoding}, we predict that $z_0$ is zero
and that each subsequent bit equals the preceding one. We set
$z_{-1}\coloneqq0$ and define the \emph{transition bit}
\begin{equation}\label{eq:transition}
 \gamma_k(z)\coloneqq z_k\oplus z_{k-1},\qquad 0\le k<p.
\end{equation}
Here $\oplus$ denotes addition modulo two, so $\gamma_k(z)=1$
precisely when our prediction for $z_k$ is wrong. In the six-bit
example $z=(111100)_2$ of
Section~\ref{sec:raw-preparation}, only $\gamma_2(z)$ is nonzero.

For a batch of $m$ copies, let $\mathbf z$ denote either the
phase labels $\mathbf u$ or the shift labels $\mathbf v$, with
$z^{(i)}$ the label of copy $i$.
We collect the transition bits at position $k$ and count the
wrong predictions across the batch,
\[
 \Gamma_k(\mathbf z)\coloneqq
 \bigl(\gamma_k(z^{(1)}),\ldots,\gamma_k(z^{(m)})\bigr)^\top
 \in\{0,1\}^m,\qquad
 \|\Gamma_k(\mathbf z)\|_1=\sum_{i=1}^m\gamma_k(z^{(i)}).
\]
For the check matrix of Lemma~\ref{lem:decoding}, we can recover
all $m$ pairs of labels from the two syndromes if each of these
$2p$ counts is at most $\tau m$, where $\tau$ is the decoding
threshold.

\Needspace{9\baselineskip}
\par\medskip\noindent\textbf{Lemma~\ref{lem:raw}} (quantitative form).
{\itshape For integers $p,w\ge1$, the circuit in
Figure~\ref{fig:raw-preparation} followed by the twirling in
Eq.~\eqref{eq:twirled} prepares $\rho_{p,w}$ with $O(pw)$ elementary
gates and $O(p)$ auxiliary qubits. At every bit position $0\le k<p$,
\begin{equation}\label{eq:transition-bound}
 \max\bigl\{\Pr[\gamma_k(u)=1],\Pr[\gamma_k(v)=1]\bigr\}
 \le \alpha_w\coloneqq12\pi^2\,4^{-w}.
\end{equation}
For any fixed $0<\tau<1$, choose an integer $w_0\ge1$ such that
$\alpha_{w_0}<\tau$. Then there exists a constant $\kappa>0$
such that for $m$ independently prepared copies of $\rho_{p,w_0}$,
\begin{equation}\label{eq:batch-transitions}
 \Pr\!\left[
 \|\Gamma_k(\mathbf u)\|_1\le\tau m \text{ and }
 \|\Gamma_k(\mathbf v)\|_1\le\tau m \text{ for all }0\le k<p
 \right]\ge 1-2p e^{-\kappa m}.
\end{equation}}

\begin{proof}
We first show how the single-copy bound in
Eq.~\eqref{eq:transition-bound} implies the bound for a batch.
For $w=w_0$, let $\mathcal E$ be the event that at least one
of the $2p$ transition counts exceeds $\tau m$. We have
\begin{equation}\label{eq:transition-tail}
\begin{aligned}
 \Pr[\mathcal E]
 &\le \sum_{k=0}^{p-1}\Bigl(
 \Pr[\|\Gamma_k(\mathbf u)\|_1>\tau m]
 +\Pr[\|\Gamma_k(\mathbf v)\|_1>\tau m]\Bigr)\\
 &\le \sum_{k=0}^{p-1}2e^{-\kappa m}=2p\,e^{-\kappa m}.
\end{aligned}
\end{equation}
In the first line, we use the union bound over the $p$ bit
positions and the two types of labels. In the second, we apply
the Chernoff bound~\cite[Chapter~2]{BLM13} to each count.
Indeed, for fixed $k$ and either type of label, the count is
a sum of $m$ independent bits, each equal to one with probability
at most $\alpha_{w_0}<\tau$ by Eq.~\eqref{eq:transition-bound}.
We can thus take
\[
 \kappa\coloneqq \tau\ln\frac{\tau}{\alpha_{w_0}}
 +(1-\tau)\ln\frac{1-\tau}{1-\alpha_{w_0}}>0.
\]
We only use independence across copies. The bits of the two
labels of a given copy may be correlated.

\par\medskip\noindent\textbf{A transition in a single copy.}
We now prove Eq.~\eqref{eq:transition-bound} for the shift label
$v$. Although the total omitted angle $\Delta(x,y)$ can grow
with $p$, we only need to bound how much it changes when we
add a power of two to $x$.

To detect a transition at position $k$ of $v$, we compare $g(x,y)$
with $g(x',y)$, where
\[
 h\coloneqq 2^{p-k-1},\qquad x'\coloneqq(x+h)\bmod M.
\]
This shift, used only in the analysis, multiplies the Fourier
coefficient $c_{u,v}$ by $\omega^{-vh}=e^{-2\pi i v/2^{k+1}}$.
The first two bits after the binary point in $v/2^{k+1}$ are
$v_k$ and $v_{k-1}$ (with $v_{-1}=0$). Whenever these bits differ,
$|\omega^{-vh}-1|\ge\sqrt2$. Thus a small mean squared change in
$g$ implies a small probability of a transition.

Let $x,y$ be independent and uniform in $\{0,\ldots,M-1\}$ and
let $K$ count the bits in which $x$ and $x'$ differ. We have
\begin{equation}\label{eq:shift-bound}
\begin{aligned}
 \Pr[\gamma_k(v)=1]
 &=\sum_{u,v=0}^{M-1}\gamma_k(v)|c_{u,v}|^2\\
 &\le \frac12\sum_{u,v=0}^{M-1}|(\omega^{-vh}-1)c_{u,v}|^2\\
 &=\frac12\,\mathbb E_{x,y}|g(x',y)-g(x,y)|^2\\
 &\le \frac12(2\pi\,2^{-w})^2\,\mathbb E_x[K^2]\\
 &\le \frac12(2\pi\,2^{-w})^2\cdot 6=12\pi^2\,4^{-w}.
\end{aligned}
\end{equation}
In the first line, we use $P(u,v)=|c_{u,v}|^2$. For the second,
suppose $\gamma_k(v)=1$. If $k\ge1$, the fractional part of
$v/2^{k+1}$ starts with $0.01$ or $0.10$ in binary and hence
lies in $[1/4,3/4)$. If $k=0$, then $v$ is odd and the fractional
part is $1/2$. In either case $\operatorname{Re}(\omega^{-vh})\le0$,
so for all $v$,
\begin{equation}\label{eq:transition-motivation}
 \gamma_k(v)\le 1-\operatorname{Re}(\omega^{-vh})
 =\tfrac12|\omega^{-vh}-1|^2.
\end{equation}

In the third line of Eq.~\eqref{eq:shift-bound}, we apply
Parseval's identity to $g(x',y)-g(x,y)$. Indeed, its Fourier
coefficient at $(u,v)$ is
\begin{equation}\label{eq:parseval}
 \frac1{M^2}\sum_{x,y=0}^{M-1}
 \bigl(g(x',y)-g(x,y)\bigr)\omega^{vx-uy}
 =\omega^{-vh}c_{u,v}-c_{u,v}
 =(\omega^{-vh}-1)c_{u,v}.
\end{equation}
Here we used $\omega^{vx}=\omega^{-vh}\omega^{vx'}$ and summed
over $x'$ in the first term (Eq.~\eqref{eq:raw-fourier-coefficients}).
With this normalization, the sum of the squared moduli of the
coefficients equals the mean squared change in $g$.

\par\medskip\noindent\textbf{Bounding the change in phase.}
For the fourth line of Eq.~\eqref{eq:shift-bound}, we bound
the contribution of each bit that changes when we add $h$ to
$x$. Writing $x'_i$ for bit $i$ of $x'$, we have
\begin{equation}\label{eq:small-coefficients}
\begin{aligned}
 |g(x',y)-g(x,y)|
 &\le |\Delta(x',y)-\Delta(x,y)|\\
 &\le 2\pi\sum_{i:\,x'_i\ne x_i}
       \sum_{\substack{0\le j<p\\i+j<p-w}}y_j2^{i+j-p}\\
 &\le 2\pi K\sum_{\ell=w+1}^\infty 2^{-\ell}
  =2\pi K\,2^{-w}.
\end{aligned}
\end{equation}
In the first line, we use $|e^{-it}-e^{-is}|\le|t-s|$. In the
second, we expand the two angles using Eq.~\eqref{eq:omitted-phase}
and apply the triangle inequality. Only the $K$ bits that change
contribute. In the last line, we use $y_j\le1$ and
$\ell=p-i-j\ge w+1$ for every omitted rotation. Squaring and
averaging over $x,y$ gives the fourth line of
Eq.~\eqref{eq:shift-bound}.

For the last line of Eq.~\eqref{eq:shift-bound}, it remains to
bound $\mathbb E_x[K^2]$. Adding $h=2^{p-k-1}$ can change only
the $k+1$ most significant bits of $x$, and we have
\[
\begin{aligned}
 \mathbb E_x[K^2]
 &=\sum_{\ell=1}^{k+1}(2\ell-1)\Pr_x[K\ge\ell]\\
 &=\sum_{\ell=1}^{k+1}(2\ell-1)2^{-(\ell-1)}\\
 &\le\sum_{\ell=1}^{\infty}(2\ell-1)2^{-(\ell-1)}=6.
\end{aligned}
\]
In the first line, we use $K^2=\sum_{\ell=1}^K(2\ell-1)$.
For the second, adding $h$ flips consecutive ones starting at
position $p-k-1$ and then the first zero, if any. Thus $K\ge\ell$
precisely when the first $\ell-1$ bits starting at that position
are all ones, which occurs with probability $2^{-(\ell-1)}$.
In the last line, we extend the sum to infinity.

This proves Eq.~\eqref{eq:transition-bound} for $v$. For the
phase label $u$, we shift $y$ by $h$, which multiplies $c_{u,v}$
by $\omega^{uh}$. Since $\Delta(x,y)=\Delta(y,x)$, the same
argument gives the bound for $u$ and completes the proof of
Eq.~\eqref{eq:batch-transitions}.

\par\medskip\noindent\textbf{Preparation cost.}
To prepare one copy of $\rho_{p,w}$, we use at most
$5pw+O(p)=O(pw)$ elementary gates. Indeed, we retain at most
$w$ controlled phase rotations for each of the $p$ qubits in
the first register (Figure~\ref{fig:raw-preparation}), and each
rotation takes three phase gates and two CNOTs. To see this,
write
\[
 e^{i\theta x_i y_j}
 =e^{i\theta x_i/2}e^{i\theta y_j/2}
  e^{-i\theta(x_i\oplus y_j)/2}.
\]
We apply $P_{\theta/2}$ to both qubits, compute their parity
into the second qubit with a CNOT, apply $P_{-\theta/2}$ to it
and undo the CNOT (see also Ref.~\cite[Corollary~5.3]{BBC+95}).
The initial Hadamards and the shifts and phase corrections for
twirling take $O(p)$ further gates and $O(p)$ reusable auxiliary
qubits (Section~\ref{sec:prelim}). The two independent shifts
in Eq.~\eqref{eq:twirled} require $2p$ random bits per copy.
For the fixed width $w_0$ chosen above, we thus prepare each
imperfect copy with $O(p)$ gates.
\end{proof}

\Needspace{17\baselineskip}
\section{Classical decoding}\label{app:decoding}

\begin{proof}[Proof of Lemma~\ref{lem:decoding}]
We show how to recover the $m$ phase labels $\mathbf u$ from the
$m/4$ sums $s^{(u)}=H\mathbf u\bmod 2^p$ of
Lemma~\ref{lem:syndrome-extraction}. We write the labels in binary,
one per row, and recover one column at a time, starting with the
least significant bit. At each step, we need only identify the
few entries that change from one column to the next.

\par\medskip\noindent\textbf{From labels to transitions.}
Let $\mathbf b_k\coloneqq(u_k^{(1)},\ldots,u_k^{(m)})^\top$ be
the column of bits at position $k$, with $0\le k<p$. By
Eq.~\eqref{eq:transition}, we have
\[
 \mathbf b_k=\mathbf b_{k-1}\oplus\Gamma_k(\mathbf u),
 \qquad \mathbf b_{-1}\coloneqq\mathbf 0.
\]
The ones in the transition vector $\Gamma_k(\mathbf u)$ mark
the bits to flip in $\mathbf b_{k-1}$. By assumption, there are
at most $\tau m$ such bits. As we show below, we can choose the
subsets $I_j$ so that the binary decoder $\Dec$ of
Ref.~\cite[Theorem~10]{SS96} recovers $\Gamma_k(\mathbf u)$ from
its \emph{binary syndrome} $H\Gamma_k(\mathbf u)\bmod 2$.
It thus suffices to determine, for each $I_j$, whether an odd
or even number of its labels undergo a transition at position $k$.

\par\medskip\noindent\textbf{Computing the binary syndrome.}
Suppose we have recovered the $k$ least significant bits of
each label. For each sum $s_j^{(u)}$, these bits determine the
carry into position $k$,
\[
 c_{j,k}\coloneqq\left\lfloor
 \frac{\sum_{i\in I_j}(u^{(i)}\bmod 2^k)}{2^k}
 \right\rfloor.
\]
We predict bit $k$ of this sum by assuming that each label
repeats its preceding bit, with $u_{-1}^{(i)}\coloneqq0$.
Since reducing the sum modulo $2^p$ leaves its $p$ least
significant bits unchanged, the measured bit $s_{j,k}$ and
our prediction $\widehat s_{j,k}$ satisfy
\[
 s_{j,k}=\left(c_{j,k}+\sum_{i\in I_j}u_k^{(i)}\right)\bmod 2,
 \qquad
 \widehat s_{j,k}\coloneqq
 \left(c_{j,k}+\sum_{i\in I_j}u_{k-1}^{(i)}\right)\bmod 2.
\]
The key observation is that comparing the measured and predicted
bits eliminates the carry and gives us precisely the parity of the
number of transitions in $I_j$. Indeed,
\begin{equation}\label{eq:streaming-syndrome}
\begin{aligned}
 \bigl(H\Gamma_k(\mathbf u)\bigr)_j\bmod 2
 &=\bigoplus_{i\in I_j}\bigl(u_k^{(i)}\oplus u_{k-1}^{(i)}\bigr)\\
 &=\left(\sum_{i\in I_j}u_k^{(i)}
        +\sum_{i\in I_j}u_{k-1}^{(i)}\right)\bmod 2\\
 &=s_{j,k}\oplus\widehat s_{j,k}.
\end{aligned}
\end{equation}
In the first line, we use the definitions of $H$ and of the
transition bits. In the second, we write $\oplus$ as addition
modulo two. The last line follows because the same carry enters
both sums and $2c_{j,k}$ is even.

\par\medskip\noindent\textbf{Recovering the next column.}
We collect the $m/4$ measured bits in $\mathbf s_k$ and our
predictions in $\widehat{\mathbf s}_k$. Applying $\Dec$ to the
binary syndrome in Eq.~\eqref{eq:streaming-syndrome} tells us
which bits of the preceding column to flip, giving
\begin{equation}\label{eq:decode-column}
 \mathbf b_k
 =\underbrace{\mathbf b_{k-1}}_{\text{previous column}}
 \oplus\Dec\Bigl(
   \underbrace{\mathbf s_k}_{\text{measured bits}}
   \oplus\underbrace{\widehat{\mathbf s}_k}_{\text{predicted bits}}
 \Bigr).
\end{equation}
Initially, all carries and predicted bits are zero, so
$\mathbf b_0=\Dec(\mathbf s_0)$. Once we know $\mathbf b_k$,
binary addition gives the carry into the next column,
$c_{j,k+1}=\lfloor(c_{j,k}+\sum_{i\in I_j}u_k^{(i)})/2\rfloor$.
Thus, by induction, we recover all $p$ columns from the same
$m/4$ measured sums. We apply $\Dec$ $p$ times to recover
$\mathbf u$ from $s^{(u)}$ and another $p$ times to recover
$\mathbf v$ from $s^{(v)}$, using the same $H$.

\par\medskip\noindent\textbf{Binary decoder.}
It remains to show how to recover $\Gamma_k(\mathbf u)$ from
the $m/4$ parities in Eq.~\eqref{eq:streaming-syndrome}.
We initially set all estimated transition bits to zero.
We say that a subset $I_j$ has a \emph{mismatch} if the parity
of our estimates in $I_j$ differs from the known parity
$s_{j,k}\oplus\widehat s_{j,k}$.

We choose the subsets so that each label belongs to exactly $d$
of them, where $d$ is a constant. We repeatedly flip a bit $i$
of our estimate for which more than half of the $d$ subsets
containing $i$ have a mismatch. When no such bit remains, we
return the current estimate even if some mismatches persist.
Each flip reverses the parity in precisely these $d$ subsets,
so it removes more mismatches than it creates. Since there are
only $m/4$ subsets, the decoder stops after at most $m/4$ flips
on every input.

\par\medskip\noindent\textbf{Choice of subsets.}
A subset with two wrong bits gives no mismatch, since the two
errors cancel modulo two. We therefore choose the subsets so
that, whenever few bits are wrong, many subsets contain exactly
one wrong bit.

We use the bipartite graph of Ref.~\cite[Theorem~5.2]{CRT23}
with $\mu=1/4$ and $\epsilon=1/8$. The $m$ vertices on the left
represent the labels and the $m/4$ vertices on the right the
subsets, with an edge between $i$ and $j$ precisely when $i\in I_j$.
Each vertex on the left has degree $d$ and each subset contains at
most a constant number of labels~\cite[Definition~2.22 and proof of Theorem~5.1]{CRT23}.
The key expansion property is that, for
some constant $\tau>0$, any $t$ labels with $1\le t\le 2\tau m$
belong collectively to at least $7dt/8$ distinct subsets.

\par\medskip\noindent\textbf{Why the decoder works.}
Following the proof of Ref.~\cite[Theorem~10]{SS96}, we first
show that whenever the number $t$ of incorrectly estimated
transition bits satisfies $1\le t\le 2\tau m$, some wrong bit
is eligible for a flip. Indeed,
\[
 \#\{\text{subsets containing exactly one wrong bit}\}
 \ge \frac{7dt}{8}-\frac{dt}{8}=\frac{3dt}{4}.
\]
To see this, recall that the $t$ wrong bits appear $dt$ times in
total across at least $7dt/8$ distinct subsets by expansion.
Counting one occurrence per such subset leaves at most $dt/8$
further occurrences, so at most $dt/8$ subsets contain more
than one wrong bit.

Each subset containing exactly one wrong bit gives a mismatch.
Averaging over the $t$ wrong bits, we find that some wrong bit
belongs to at least $3d/4>d/2$ mismatched subsets and can
therefore be flipped.

Since the decoder may also flip a correct bit, it remains to
show that the number of wrong bits never exceeds $2\tau m$.
Initially, $r\coloneqq\|\Gamma_k(\mathbf u)\|_1\le\tau m$ bits
are wrong, giving at most $dr$ mismatches. If $r=0$, the decoder
stops immediately. Otherwise, reaching $2r$ wrong bits would
require at least $3dr/2>dr$ mismatches by the bound above, yet
each flip decreases their number. Since each flip changes the
number of wrong bits by one, this number stays below
$2r\le 2\tau m$. The decoder therefore stops only when all bits
are correct, returning $\Gamma_k(\mathbf u)$.

\par\medskip\noindent\textbf{Decoding cost.}
The graph construction gives an unbounded sequence of batch sizes
divisible by four, with successive sizes differing by at most a
constant factor~\cite[proof of Lemma~A.12 and Appendix~B]{CRT23}.
We list the subsets once in $O(m\operatorname{polylog}m)$ bit
operations~\cite[Theorem~5.2]{CRT23}.

Decoding one column takes $O(m)$ word operations on every input.
Indeed, we compute the predictions and list the bits eligible
for a flip in $O(m)$ operations. Each of the at most $m/4$ flips
affects only $d$ subsets of constant size, so we can update the
list in constant time per flip~\cite[Lemma~9]{SS96}. We then use
the resulting column to update the carries in $O(m)$ operations,
even if the transition bound fails.

Decoding all $p$ columns of either $\mathbf u$ or $\mathbf v$
thus takes $O(mp)$ word operations, or $O(mp\log(mp))$ bit
operations since each carry has constant size and each index
takes $O(\log(mp))$ bits. We store the labels and sums in
$O(mp)$ bits and reuse $O(m\log m)$ bits for the subsets
and the decoder.
\end{proof}

\section{Lower bound on the number of quantum operations}\label{app:lower-bound}

\begin{proof}[Proof of the lower bound in Theorem~\ref{thm:main}]
Suppose we use fewer than $n/2$ elementary quantum operations
for every sequence of measurement outcomes. On input $\ket{0^n}$,
let $\rho$ and $\sigma$ be the outputs of $\widetilde{\Fcal}_n$
and $\Fcal_n$, respectively. Since $F_{2^n}\ket{0^n}=\ket+^{\otimes n}$,
we test for the ideal output by measuring $\{P,I-P\}$, where
$P\coloneqq(\ket+\bra+)^{\otimes n}=\sigma$. Writing
$q\coloneqq\Tr(P\rho)$ for the probability that $\rho$ passes
this test, we have
\[
\begin{aligned}
 \dnorm{\widetilde{\Fcal}_n-\Fcal_n}
 &\ge \|\rho-\sigma\|_1\\
 &\ge \bigl|\Tr[P(\rho-\sigma)]\bigr|
      +\bigl|\Tr[(I-P)(\rho-\sigma)]\bigr|\\
 &=|q-1|+|1-q|\\
 &=2(1-q)\ge 1.
\end{aligned}
\]
In the first line, we lower-bound the diamond norm by choosing
the input $\ket{0^n}$. In the second, we use that a measurement
cannot increase the trace-norm distance. In the third, the
outcome probabilities are $(q,1-q)$ on $\rho$ and $(1,0)$ on
$\sigma$, so each outcome contributes $1-q$ to the distance.

For the last inequality, recall that each operation acts on at
most two qubits and that we return the output to the input wires.
Thus, for every sequence of measurement outcomes, at least one
output qubit remains untouched in $\ket0$, so the probability of
passing the test is at most $|\langle+|0\rangle|^2=1/2$.
Even if the untouched qubit depends on the outcomes, averaging
over them still gives $q\le1/2$. This contradicts the assumption
that the diamond-norm error is at most $\eps<1$.
\end{proof}

\end{document}